\documentclass[twocolumn,epjc3]{svjour3}

\journalname{European Physical Journal C}
\date{}

\usepackage[utf8]{inputenc}
\usepackage{graphicx}
\usepackage{amsmath,amssymb,booktabs}
\usepackage{microtype}
\usepackage{placeins}
\usepackage[hidelinks]{hyperref}

\allowdisplaybreaks[1]
\begin{document}

\title{Radial oscillations and stability of charged anisotropic
quark stars: the role of the anisotropy response}

\author{
D. Santana\thanksref{e3,addr3}
\and
J. Andrade\thanksref{e5,addr3}
}

\thankstext{e3}{e-mail:
\href{mailto:diego.santana@espoch.edu.ec}
{\nolinkurl{diego.santana@espoch.edu.ec}}}
\thankstext{e5}{e-mail:
\href{mailto:julio.andrade@espoch.edu.ec}
{\nolinkurl{julio.andrade@espoch.edu.ec}}}

\institute{
Facultad de Ciencias, Escuela Superior Politécnica de Chimborazo (ESPOCH),
Riobamba 060155, Ecuador\label{addr3}
}

\maketitle

\begin{abstract}
This work is devoted to the radial stability of charged anisotropic
stars described by an exact Einstein--Maxwell solution and the radial
MIT bag relation. We consider different Lagrangian responses of the
anisotropy without modifying the equilibrium configuration. From the
self-adjoint pulsation equations, including the surface term associated
with self-bound matter, we obtain differential and finite relations
between the eigenvalues and the constitutive response. By assuming a
local material energy in spherical symmetry, we find that the response
to particle compression is fixed, whereas the response to tangential
deformation remains free. We construct explicit energies satisfying
this restriction and find opposite stability signs for the same
neutral or charged equilibrium. The ordering of the marginal curves
reverses at a numerically resolved crossing as the charge is varied.
Furthermore, opposite signs occur for two local energies with positive
Hessians in the chosen logarithmic strain variables and identical radial
characteristic speed $c/\sqrt{3}$. The disagreement also persists at
very small charge, where the idealized Schwinger rate is exponentially
suppressed. Shooting and Galerkin calculations support these results.
Thus static physical acceptability, a fixed radial bag relation and
causal radial propagation do not suffice to determine radial stability.
The construction is restricted to spherical material deformations and
does not establish a complete microscopic or three-dimensional causal
constitutive theory.
\keywords{Relativistic stars \and Radial pulsations \and Pressure anisotropy \and Constitutive response \and Einstein--Maxwell equations}
\end{abstract}

\section{Introduction}
The description of matter in the interior of relativistic compact
objects remains an open problem. In particular, the possibility of
modelling these objects as self-bound quark stars is of interest since,
in the bag model, the density at zero pressure is different from zero
\cite{chodos1974,witten1984,farhi,alcock1986}. In this work we use the MIT bag relation for the radial
pressure. Note that such a relation does not establish the absolute
stability of strange matter and, in the case of an anisotropic fluid,
does not give us the tangential pressure. If the fluid is also charged,
both the anisotropy and the electric field must be taken into account
in the equilibrium of the star and in the study of its perturbations.

The influence of unequal principal pressures on relativistic stellar
models has been studied since the work of Bowers and Liang
\cite{bowers1974}. For a discussion of possible sources of anisotropy
and their effects on self-gravitating systems, see Ref.~\cite{herrera1997}.
In fact, departures from isotropic pressure can also arise during the
evolution of a fluid distribution \cite{herrera2020}. In the case of
charged spheres, both the equilibrium and the radial stability have
been studied within the Einstein--Maxwell theory
\cite{bekenstein1971,defelice1999,brillante2014}.

In order to establish the stability of a relativistic compact object
against small radial perturbations, one has to study the sign of the
squared frequency of the fundamental mode \cite{chandrasekhar1964,chandra1964apj,bardeen1966}.
For charged strange stars, the conservation of charge along a sequence
of equilibrium configurations and during a perturbation plays an
important role \cite{chargedstability}. In the case of anisotropic
strange stars, the prescription for the anisotropy, particularly at
the surface of the star, is also relevant \cite{anisostability}.
The radial perturbation equations and quasi-local equations of state
for anisotropic fluids have been studied in Refs.~\cite{dev2003,horvat,isayev2017,pretel}.
The effects of anisotropy on interacting quark stars have also been
analysed in Ref.~\cite{pretel2024}.
More recently, different anisotropy prescriptions have been considered
for quark stars with similar global properties \cite{panotopoulos2026}.
However, two stars with the same mass and radius need not have the same
matter distribution. Even if their static matter distributions coincide,
we still have to specify how the anisotropy changes during the motion.

It is worth mentioning that the distinction between the equilibrium
and the response of matter to a radial perturbation is not exclusive
to anisotropic stars. Already in Ref.~\cite{chanmugam1977} the radial
stability of cold stars was studied for different assumptions about
nuclear relaxation. In hybrid stars the time scale of the conversion
between phases can modify the onset of instability
\cite{pereira2018,rau2023}. Similarly, the stable branch can extend
beyond the mass maximum when the particle composition is kept fixed
during the oscillations \cite{canullan2025,ghosh2025}. The dependence
on the adiabatic index has also been examined for exact electrically
charged configurations \cite{masa2023}. In the present work we
consider a different freedom: the radial relation between pressure
and density remains fixed, while the response of the pressure
anisotropy to deformation is varied.

In Ref.~\cite{santana_radial2026} neutral self-bound configurations
were studied considering two responses,
namely the conservation of the anisotropy and the conservation of its
ratio to the enthalpy density of each material shell. Different spectra
were obtained, although the fundamental squared frequencies were
positive for all 24 combinations considered in that work. On the other
hand, in Ref.~\cite{santana_charged2026} an exact family of charged
solutions was constructed and its static admissibility was analysed
analytically. The radial stability of those configurations was not
studied. Here we use that family in order to address this problem.

Specifically, in the present work we are interested in the response
of the pressure anisotropy rather than in obtaining another solution
of the static field equations. We retain the radial bag relation and
assume that the electric charge moves with the fluid. In this way we
can study, separately, the influence of the enthalpy and the geometric
contributions to the Lagrangian perturbation of the anisotropy. By
writing the pulsation equations in self-adjoint form we obtain a
variational criterion for instability, differential and finite
relations between eigenvalues and constitutive parameters, sufficient
conditions for ordering the spectra, and a bound involving the
fundamental eigenfunction of a reference response alone. As we shall
see, for a restricted set of configurations the sign of the fundamental
squared frequency changes without any modification of the equilibrium
observables. We also examine the limit of small electric charge in
view of the restrictions suggested by the Schwinger field scale.

Now, the fact that one can prescribe a Lagrangian perturbation of
the anisotropy does not necessarily imply that such a prescription
can be obtained from a material energy. In view of the developments
in relativistic elasticity \cite{carter1972,beig2003,karlovini2003,karlovini2004,alho2022,alho2024,alho2024scale},
we shall impose the integrability of the spherical work relation at
fixed material label. We find that one of the response coefficients
is determined, while the other remains free. We construct material
energies satisfying this condition and study whether the change of
stability persists. We also consider a neutral configuration for which
two such energies have positive Hessians in the chosen logarithmic
variables. These constructions refer to spherical deformations and
not to a complete three-dimensional elastic constitutive law.

The work is organized as follows. In Sect.~\ref{sec:background} we
introduce the equilibrium solution and the assumptions concerning the
matter sector. In Sect.~\ref{sec:linear_radial_dynamics} we obtain the
radial perturbation equations and the corresponding boundary
conditions, and in Sect.~\ref{sec:spectral_formulation} we study the
spectral and variational problem. Section~\ref{sec:numerical_results}
is devoted to the numerical results, including the reference models,
the anisotropy response and the weak-charge regime. In
Sect.~\ref{sec:integrable-results} we restrict the comparison to
responses compatible with a local material energy. In Sect.~\ref{sec:discussion} we discuss the physical implications
and limitations of the results, and in Sect.~\ref{sec:conclusions} we
summarize the main conclusions.

\section{Equilibrium background and constitutive assumptions}
\label{sec:background}

Let us first introduce the equilibrium solution and the assumptions
that will be used in perturbing it. Note that the metric functions and
the static matter sector give us the equilibrium configuration but do
not determine how the anisotropy responds to a radial displacement.
In what follows we assume that the charge moves with the fluid, the
radial bag relation is preserved and the Lagrangian response of the
material anisotropy is prescribed by an instantaneous effective law.

Throughout this work we use geometrized Gaussian units, $G=c=1$, and the
metric signature $(+---)$. Let us consider the static line element
\begin{equation}
\begin{aligned}
ds^2&=e^{\nu(r)}dt^2-H(r)^{-1}dr^2-r^2d\Omega^2,\\
H&=e^{-\lambda}.
\end{aligned}
\label{eq:rp_metric}
\end{equation}
The coordinate $r$ is the areal radius, while $t$ is normalized by
matching to an asymptotically flat exterior. The material stress tensor
and electromagnetic contribution are
\begin{align}
T^\mu{}_\nu
&=\operatorname{diag}(\rho,-p_r,-p_t,-p_t),\\
S^\mu{}_\nu
&=\frac{q^2}{8\pi r^4}\operatorname{diag}(1,1,-1,-1).
\label{eq:rp_sources}
\end{align}
Throughout this work, $\rho$, $p_r$, and $p_t$ refer to material
variables. We introduce
\begin{equation}
\begin{gathered}
\Pi=p_t-p_r,\qquad w=\rho+p_r,\\
v=\frac{\nu'}{2},\qquad C=\frac{qq'}{4\pi r^4},
\end{gathered}
\label{eq:rp_definitions}
\end{equation}
where $v$ is a background metric gradient, not a fluid velocity.

The Einstein--Maxwell field equations for this geometry read
\begin{align}
8\pi\rho+\frac{q^2}{r^4}
&=\frac{1-H}{r^2}-\frac{H'}{r},
\label{eq:rp_density}\\
8\pi p_r-\frac{q^2}{r^4}
&=H\left(\frac{1}{r^2}+\frac{\nu'}{r}\right)
-\frac{1}{r^2},
\label{eq:rp_pressure}\\
8\pi p_t+\frac{q^2}{r^4}
&=H\left(v'+v^2+\frac{v}{r}\right)
+\frac{H'}{2}\left(v+\frac{1}{r}\right).
\label{eq:rp_tangential}
\end{align}
Conservation of the total stress tensor gives
\begin{equation}
p_r'=-wv+\frac{2\Pi}{r}+C.
\label{eq:rp_tov}
\end{equation}
Two useful consequences of the background equations are
\begin{align}
H'&=2Hv-8\pi rw,
\label{eq:rp_Hidentity}\\
v'&=\frac{8\pi(p_r+\Pi)+q^2/r^4}{H}
-v^2-\frac{v}{r}\nonumber\\
&\quad-\frac{H'}{2H}\left(v+\frac{1}{r}\right).
\label{eq:rp_videntity}
\end{align}
These identities eliminate unnecessary background derivatives from
the pulsation equations.

The equilibrium family, derived and analytically examined in Ref.~\cite{santana_charged2026}, is specified by
\begin{equation}
\begin{gathered}
p_r=\frac{\rho-4\mathcal B}{3},\\
e^\nu=b^2\left(1+\frac{r^2}{a^2}\right),
\qquad
q=\sqrt{\varepsilon}\,\frac{r^3}{a^2},
\end{gathered}
\label{eq:rp_equilibrium_choices}
\end{equation}
with $\mathcal B>0$ and $\varepsilon\geq0$. The sign of the charge
has been chosen positive; reversing it leaves the equilibrium and
frozen-charge radial spectrum unchanged. Defining
\begin{equation}
z=\frac{r^2}{a^2},\qquad
y=\frac{R^2}{a^2},\qquad
\beta=8\pi\mathcal Ba^2,
\label{eq:rp_dimensionless_background}
\end{equation}
the regular radial metric is
\begin{equation}
H(z)=
\frac{N_0(z)+\beta N_B(z)+\varepsilon N_E(z)}
{30(1+z)^3},
\label{eq:rp_Hexact}
\end{equation}
where
\begin{align}
N_0(z)&=30+60z+45z^2+12z^3,\\
N_B(z)&=-20z-45z^2-36z^3-10z^4,\\
N_E(z)&=-15z^2-36z^3-30z^4-\frac{60}{7}z^5.
\label{eq:rp_polynomials}
\end{align}
The material profiles follow from
Eqs.~\eqref{eq:rp_density}--\eqref{eq:rp_tangential}.

The stellar surface is defined by $p_r(R)=0$ and is matched to a
Reissner--Nordstr\"om exterior without a surface layer or a surface
charge sheet. Consequently,
\begin{align}
\rho(R)&=4\mathcal B,\qquad
\frac QR=\sqrt{\varepsilon}\,y,\\
b^2&=\frac{1-\varepsilon y^2}{1+3y},\\
H(R)&=\frac{(1-\varepsilon y^2)(1+y)}{1+3y},
\label{eq:rp_matching}\\
\frac MR&=\frac{y+\varepsilon y^2(1+2y)}{1+3y}.
\label{eq:rp_compactness}
\end{align}
For $y>0$, the matching condition fixes
\begin{equation}
\beta=
\frac{
\displaystyle
\frac{30(1+y)^4(1-\varepsilon y^2)}{1+3y}
-N_0(y)-\varepsilon N_E(y)}
{N_B(y)}.
\label{eq:rp_beta_matching}
\end{equation}

The normalized charge parameter used below is defined with the static
surface-pressure restriction
\begin{equation}
\begin{aligned}
\varepsilon_{\max}(y)
&=\frac{21(2y^3+6y^2+3y-5)}{D_E(y)},\\
D_E(y)&=540y^5+2662y^4+5200y^3\\
&\quad+4977y^2+2261y+350.
\end{aligned}
\label{eq:static-charge-bound}
\end{equation}
The survey is restricted to $0.75\leq y\leq4$ and
$0\leq\varepsilon\leq\varepsilon_{\max}(y)$. This endpoint follows
from $p_t(R)\geq0$. Reference~\cite{santana_charged2026} establishes
static material admissibility analytically for $y\geq y_0\simeq
0.64743$ over this charge interval using exact Bernstein-polynomial
sign certificates. Thus the present survey lies inside the certified
material domain. The grid checks below remain useful as implementation
tests, in particular for the total stress tensor. They are not a new
proof of the analytical bounds.

For the matter sector we consider the following energy inequalities
\begin{equation}
\begin{gathered}
\rho\geq0,\qquad \rho+p_r\geq0,\qquad \rho+p_t\geq0,\\
\rho-p_r\geq0,\qquad \rho-p_t\geq0,\\
\rho+p_r+2p_t\geq0.
\end{gathered}
\label{eq:static-energy-tests}
\end{equation}
The same combinations are evaluated using the total eigenvalues
\begin{equation}
\begin{aligned}
\rho_{\rm tot}&=\rho+\frac{q^2}{8\pi r^4},\\
P_{r,\rm tot}&=p_r-\frac{q^2}{8\pi r^4},\\
P_{t,\rm tot}&=p_t+\frac{q^2}{8\pi r^4}.
\end{aligned}
\end{equation}
For the material sector, the tested combinations include the
dominant-energy requirements because the material pressures are
nonnegative in the sampled domain. For the total sector, testing
both $\rho_{\rm tot}+P_{i,\rm tot}$ and
$\rho_{\rm tot}-P_{i,\rm tot}$ implements the corresponding
absolute-value requirements even if a total principal pressure is
negative. For static perfect fluids, a systematic discussion of
physical acceptability can be found in Ref.~\cite{delgaty1998}.
For the domain used here, an independent exact sign certificate
is described below, supplementing the finite-grid checks. Only backgrounds with a regular centre, $H>0$, $e^\nu>0$,
$w>0$, and the stated equilibrium acceptability conditions are
considered below.

\paragraph{Exact admissibility on the survey domain.}
The matching expression for $\beta$ is affine in $\varepsilon$ at fixed
$y$, as are $H$, $p_r$, $p_t$, $\rho$ and their radial derivatives
with respect to $z$ (with the common positive dimensionless material
normalization). Consequently, it suffices to certify the two charge
endpoints $f_Q=0,1$. We give an independent rational-arithmetic check
on the compact domain $3/4\leq y\leq4$ used in this work, without
extrapolating its result to an untested parameter range.
Set $t=z/y$ and $u=(4y-3)/13$, so $(t,u)\in[0,1]^2$.
For each rational profile at each charge endpoint, clear its strictly
positive denominator and express the numerator as a tensor-product
Bernstein polynomial \,\cite{farouki2012}
\begin{equation}
 F(t,u)=\sum_{i=0}^{m}\sum_{j=0}^{n} b_{ij}
 {m\choose i}t^i(1-t)^{m-i}
 {n\choose j}u^j(1-u)^{n-j}.
\end{equation}
If $F=\sum_{kl}c_{kl}t^ku^l$, its coefficients are
\begin{equation}
 b_{ij}=\sum_{k=0}^{i}\sum_{l=0}^{j}
 c_{kl}\frac{{i\choose k}}{{m\choose k}}
 \frac{{j\choose l}}{{n\choose l}}.
\end{equation}
All the operations in this certificate are exact rational operations;
nonnegative coefficients imply nonnegativity everywhere on the
rectangle, and strictly positive coefficients imply strict positivity.
The denominators are tested in the same manner. The rational construction detailed in \ref{app:reproduce}
gives the following results, without any subdivision of the rectangle:
\begin{table}[tbp]
\centering
\caption{Exact Bernstein sign checks at the charge endpoints on the
full closed survey rectangle. The symbol $+$ means all numerator
coefficients are strictly positive, while $\geq0$ allows zero
coefficients. Material quantities use the positive factor $8\pi a^2$.}
\label{tab:bernstein-v3}
\small
\begin{tabular}{lcc}
\toprule
Quantity & $f_Q=0$ & $f_Q=1$\\
\midrule
$\beta,\ H,\ b^2,\ (1-H)/z$ & $+$ & $+$\\
$p_r$ & $\geq0$ & $\geq0$\\
$p_t$ & $+$ & $\geq0$\\
$\rho,\ \rho-p_r,\ \rho-p_t$ & $+$ & $+$\\
$-dp_r/dz,\ -dp_t/dz$ & $+$ & $+$\\
\bottomrule
\end{tabular}
\end{table}
The limit of $(1-H)/z$ is understood at $z=0$. Affine interpolation
in $\varepsilon$ gives the same inequalities at every intermediate
charge. Since $\rho=3p_r+4\mathcal B$, the density also decreases
outwards. Positivity of $\beta$, $H$, $b^2$ and $\rho$ ensures the
positive metric and inertial factors used in the radial problem;
$\mu=1-H$ is strictly positive for $r>0$. These are static
inequalities, not a causal or dynamical stability criterion.
The material stress tensor obeys NEC, WEC, DEC and SEC by the
certified inequalities. The electromagnetic tensor separately obeys
these conditions: if $u_E=q^2/(8\pi r^4)\geq0$, its principal
variables are $(u_E,-u_E,u_E,u_E)$. Each of the required total
energy-condition combinations is the sum of two nonnegative ones.
Thus the total inequalities follow analytically as well.
Finally, $b^2>0$ implies $Q^2/R^2<1$. Equation~\eqref{eq:rp_compactness}
gives $M/R-Q^2/R^2=y(1-\varepsilon y^2)/(1+3y)>0$.
The exterior lapse $1-2M/r+Q^2/r^2$ therefore increases for $r\geq R$
and is positive there by matching. No exterior horizon lies in the
physical domain $r\geq R$.

We perturb the star within spherical symmetry and write the radial
displacement as
\begin{equation}
\xi(t,r)=\xi(r)e^{i\omega t}.
\label{eq:rp_displacement}
\end{equation}
The displacement $\xi$ has dimensions of length. The harmonic
factor is suppressed in subsequent expressions, and Eulerian and
Lagrangian perturbations are related by
\begin{equation}
\Delta_{\!L}X=\delta X+\xi X'.
\label{eq:rp_lagrangian_definition}
\end{equation}
The metric perturbations are retained. In particular, the
perturbed temporal potential is not constrained to remain within
the equilibrium ansatz in Eq.~\eqref{eq:rp_equilibrium_choices}.

For the electric current, we assume $j^\mu=\sigma u^\mu$, with no
conduction relative to the material. Conservation of the charge
attached to each shell then gives
\begin{equation}
\begin{gathered}
\Delta_{\!L}q=0,\qquad \delta q=-\xi q',\\
(\delta q)'=-\xi'q'-\xi q''.
\end{gathered}
\label{eq:rp_charge_perturbations}
\end{equation}
Thus, $q\propto r^3$ is an equilibrium prescription, not a condition
to be reimposed at every instant in the Eulerian radius. The
electrical assumptions used in a radial-mode calculation must be
distinguished from the choice of an equilibrium charge profile
\cite{chargedstability}.

The radial bag relation is retained during the motion with
$\Delta_{\!L}\mathcal B=0$:
\begin{equation}
\Delta_{\!L}p_r=\frac13\Delta_{\!L}\rho.
\label{eq:rp_radial_response}
\end{equation}
This assumption specifies the radial material response but does
not determine the tangential one. To make the latter explicit, let
$s$ be a material label satisfying $\Delta_{\!L}s=0$, chosen so that
$s=r/R$ in the reference equilibrium. This definition does not
identify $s$ with the instantaneous ratio of the displaced radius
to the moving stellar radius.

Let $\rho_0(s)$ and $\Pi_0(s)$ denote the equilibrium profiles
attached to these shells. We consider the effective constitutive
extension
\begin{equation}
\begin{aligned}
\Pi(\rho,s)&=\Pi_0(s)+\chi(s)[\rho-\rho_0(s)],\\
\chi(s)&=\kappa s^2,
\end{aligned}
\label{eq:rp_constitutive_extension}
\end{equation}
where $\kappa$ is real and dimensionless. To linear order,
\begin{equation}
\begin{aligned}
\Delta_{\!L}\Pi&=\chi\,\Delta_{\!L}\rho,\\
\delta\Pi&=\chi\,\Delta_{\!L}\rho-\xi\Pi'.
\end{aligned}
\label{eq:rp_anisotropy_response}
\end{equation}
The factor $s^2$ preserves central isotropy for regular
perturbations. The reference choice $\kappa=0$ freezes the
Lagrangian anisotropy, $\Delta_{\!L}\Pi=0$, while generally leaving
$\delta\Pi=-\xi\Pi'$ nonzero.

This closure defines a family of linear responses about the same
static configuration. It is not a microscopic equation of state,
and the equilibrium equations do not select a preferred value of
$\kappa$. Its purpose is to separate the influence of the material
response from the influence of changing the equilibrium itself,
a distinction that is essential in anisotropic pulsation problems
\cite{horvat,pretel}. Moreover, because the reference profiles in
Eq.~\eqref{eq:rp_constitutive_extension} belong to each chosen star,
varying the equilibrium parameters does not automatically generate
a sequence of one universal material model.

\section{Linear radial dynamics and boundary conditions}
\label{sec:linear_radial_dynamics}

In order to obtain the equations governing the radial motion we
perturb the Einstein constraints and the conservation equation of the
total energy--momentum tensor. From the temporal--radial field
equation we obtain
\begin{equation}
\delta H=8\pi rw\xi,
\label{eq:rp_deltaH}
\end{equation}
and, from the radial field equation,
\begin{equation}
\delta\nu'=
\frac{
8\pi r\,\delta p_r
-2q\,\delta q/r^3
-(r^{-1}+\nu')\delta H}
{H}.
\label{eq:rp_deltanu}
\end{equation}
Equation~\eqref{eq:rp_deltaH} follows by integrating the linear
temporal--radial constraint in time in the displacement-generated
dynamical sector. The marginal case $\omega^2=0$ is obtained by
continuation of that sector, rather than by adding an arbitrary
static change of the equilibrium parameters.

On the other hand, from the density constraint we obtain
\begin{equation}
\delta\rho=
-\frac1{r^2}(r^2w\xi)'
-\frac{q\,\delta q}{4\pi r^4}.
\label{eq:rp_delta_density_constraint}
\end{equation}
Substituting Eq.~\eqref{eq:rp_charge_perturbations} and using
Eq.~\eqref{eq:rp_tov}, the Lagrangian density perturbation becomes
\begin{equation}
\Delta_{\!L}\rho=
-w\left(\xi'+\frac{2\xi}{r}-v\xi\right)
-\frac{2\Pi}{r}\xi.
\label{eq:rp_deltaLrho}
\end{equation}
Note that the explicit contribution of charge has disappeared from
this expression because charge is conserved on each moving shell.
However, charge still enters through the equilibrium profiles and the
perturbed force equation.

It is worth noticing the last term in Eq.~\eqref{eq:rp_deltaLrho}.
If $n$ denotes the conserved particle density, then from the
conservation of its current we have
\begin{equation}
\frac{\Delta_{\!L}n}{n}
=-\left(\xi'+\frac{2\xi}{r}-v\xi\right),
\end{equation}
and hence
\begin{equation}
\Delta_{\!L}\rho=
w\frac{\Delta_{\!L}n}{n}-\frac{2\Pi}{r}\xi.
\label{eq:rp_anisotropic_work}
\end{equation}
Independently imposing the isotropic first-law relation
$\Delta_{\!L}\rho=w\Delta_{\!L}n/n$ would remove the work associated
with anisotropic deformation and would therefore be inconsistent
in general. The radial bag relation is used here as an effective
stress response, without adding that extra isotropic thermodynamic
assumption.

In order to integrate the perturbation equations, let us define
\begin{equation}
\zeta=\frac{\xi}{r},\qquad \eta=\Delta_{\!L}p_r.
\label{eq:rp_integration_variables}
\end{equation}
Using Eq.~\eqref{eq:rp_radial_response} in
Eq.~\eqref{eq:rp_deltaLrho} gives
\begin{equation}
\zeta'=
\left(v-\frac3r-\frac{2\Pi}{rw}\right)\zeta
-\frac{3\eta}{rw}.
\label{eq:rp_zeta_equation}
\end{equation}
In terms of these variables the remaining material perturbations read
\begin{align}
\delta p_r&=\eta-r\zeta p_r',\\
\delta\rho&=3\eta-r\zeta\rho',
\label{eq:rp_material_perturbations}\\
\delta\Pi&=3\chi\eta-r\zeta\Pi',\\
\delta p_t&=\delta p_r+\delta\Pi.
\label{eq:rp_anisotropic_perturbations}
\end{align}

For the adopted harmonic convention, the radial component of
total stress-tensor conservation is
\begin{align}
\omega^2we^{\lambda-\nu}\xi
&=(\delta p_r)'
+v(\delta\rho+\delta p_r)
+\frac w2\delta\nu'\nonumber\\
&\quad-\frac{2\delta\Pi}{r}
-\frac{q'\delta q+q(\delta q)'}{4\pi r^4}.
\label{eq:rp_primitive_force}
\end{align}
The inertial factor is the material quantity $w$: the
electromagnetic energy density and radial pressure cancel in their
contribution to $\rho_{\rm tot}+P_{r,\rm tot}$. The sign of the
electrical term follows from perturbing the outward equilibrium
force $C=qq'/(4\pi r^4)$ at fixed Eulerian radius.

Now, without specifying the Lagrangian response of the anisotropy,
we can write the pressure equation in the form
\begin{align}
\eta'={}&
\zeta\left[
\omega^2rw e^{\lambda-\nu}
-4p_r'+rwv^2\right.\nonumber\\
&\left.
-\frac{8\pi rw}{H}
\left(p_r+\frac{q^2}{8\pi r^4}\right)
+2\Pi\left(\frac4r+v\right)+2\Pi'
\right]\nonumber\\
&+2\Pi\zeta'
-\left(v+\frac{4\pi rw}{H}\right)\eta
+\frac2r\delta\Pi.
\label{eq:rp_unclosed_pressure}
\end{align}
This expression follows from
Eqs.~\eqref{eq:rp_primitive_force}, \eqref{eq:rp_deltanu}, and the
equilibrium identities
\eqref{eq:rp_Hidentity}--\eqref{eq:rp_videntity}. It is useful for
comparing different material closures and for checking the
implementation against the primitive force equation.

Substitution of the density-response closure cancels the explicit
terms proportional to $\Pi'$. Eliminating $\zeta'$ then produces
\begin{align}
\zeta'&=A_1\zeta-A_2\eta,
\label{eq:rp_closed_one}\\
\eta'&=(B_0+\omega^2B_\omega)\zeta+B_1\eta,
\label{eq:rp_closed_two}
\end{align}
with
\begin{align}
A_1&=v-\frac3r-\frac{2\Pi}{rw},
& A_2&=\frac3{rw},
\label{eq:rp_Acoefficients}\\
B_\omega&=\frac{rw}{He^\nu},
\label{eq:rp_Bomega}\\
B_0&=-4p_r'+rwv^2
-\frac{8\pi rw}{H}
\left(p_r+\frac{q^2}{8\pi r^4}\right)\nonumber\\
&\quad+\frac{2\Pi}{r}+4\Pi v-\frac{4\Pi^2}{rw},
\label{eq:rp_Bzero}\\
B_1&=-v-\frac{4\pi rw}{H}
+\frac{6\chi}{r}-\frac{6\Pi}{rw}.
\label{eq:rp_Bone}
\end{align}
All coefficients are known background functions once
$(y,\varepsilon)$ and $\kappa$ have been selected. This form
requires neither $p_r''$ nor numerical derivatives of the evolving
perturbations. The derivative $p_r'$ can be evaluated directly
from the exact background or from Eq.~\eqref{eq:rp_tov}.

We can check the equations by considering their limiting cases. For
$\Pi=0$ and $\chi=0$, the system reduces to
\begin{align}
\zeta'&=\left(v-\frac3r\right)\zeta-\frac{3\eta}{rw},\\
\eta'&=\left[
\omega^2rw e^{\lambda-\nu}-4p_r'+rwv^2
\right.\nonumber\\
&\left.\qquad
-\frac{8\pi rw}{H}
\left(p_r+\frac{q^2}{8\pi r^4}\right)
\right]\zeta\nonumber\\
&\quad-\left(v+\frac{4\pi rw}{H}\right)\eta.
\label{eq:rp_charged_isotropic_limit}
\end{align}
This is the charged perfect-fluid system with $\Gamma p=w/3$
\cite{chargedstability,brillante2014}. It is worth checking the
charge-gradient contribution explicitly, in view of the correction
reported in Ref.~\cite{bissessur2026} to the charged interacting-quark-star
pulsation equations of Refs.~\cite{goncalves2020,zhang2021}.
Using $p_r'=-wv+qq'/(4\pi r^4)$ in the isotropic limit of
Eq.~\eqref{eq:rp_Bzero}, we obtain
\[
\frac{B_0}{r}=w\left[v^2+\frac{4v}{r}
-\frac{8\pi p_r+q^2/r^4}{H}\right]-\frac{qq'}{\pi r^5}.
\]
Thus the charge-gradient term is already included through the
background pressure derivative in our first-order system. This
algebraic check concerns that term, rather than a numerical
reproduction of the interacting-quark-star models of
Ref.~\cite{bissessur2026}. Setting $q=0$ in
Eq.~\eqref{eq:rp_unclosed_pressure} recovers the neutral anisotropic
system of Ref.~\cite{pretel}, after identifying its relative
displacement with $\zeta$ and translating its metric convention.
For the present equilibrium family, however, $\varepsilon=0$
does not generally imply $\Pi=0$.

In order to ensure regularity at the centre of the star we require
\begin{equation}
\begin{gathered}
\xi=\mathcal{O}(r),\qquad
\zeta=\zeta_c+\mathcal{O}(r^2),\\
\eta=\eta_c+\mathcal{O}(r^2).
\end{gathered}
\end{equation}
Since $\Pi=\mathcal{O}(r^2)$ and $v=\mathcal{O}(r)$, cancellation of the $1/r$ terms
in Eq.~\eqref{eq:rp_closed_one} gives
\begin{equation}
\eta_c=-w_c\zeta_c.
\label{eq:rp_central_bc}
\end{equation}
The homogeneous system permits the normalization $\zeta_c=1$.
This fixes the representation of an eigenfunction, not the
physical amplitude of the motion.

At the moving surface, continuity of radial traction must be
imposed on the complete stress tensor. Because the charge is
continuous and comoving, the electromagnetic radial traction
agrees on both sides. The remaining material condition is
\begin{equation}
\eta(R)=\Delta_{\!L}p_r(R)=0.
\label{eq:rp_surface_bc}
\end{equation}
It is not equivalent to $\delta p_r(R)=0$; in fact,
\begin{equation}
\delta p_r(R)=-\xi(R)p_r'(R).
\end{equation}
No condition $\xi(R)=0$ is imposed, and a nonzero equilibrium
tangential surface pressure is allowed.

For the density-response family in
Eq.~\eqref{eq:rp_constitutive_extension},
Eq.~\eqref{eq:rp_surface_bc} also implies
$\Delta_{\!L}\rho(R)=\Delta_{\!L}\Pi(R)=0$.
These are consequences of the constitutive relations, not
additional independent boundary conditions. They must not be
extended automatically to a different anisotropic response.
The finite surface density ensures that $w(R)=4\mathcal B$ is
nonzero, so the closed system does not require division by a
vanishing material pressure.

The same boundary conditions are consistent with conservation
of the exterior parameters. Defining the charged mass function by
\begin{equation}
H=1-\frac{2m}{r}+\frac{q^2}{r^2},
\qquad
m'=4\pi r^2\rho+\frac{qq'}r,
\end{equation}
the metric constraint gives
\begin{equation}
\delta m=-4\pi r^2w\xi+\frac{q\,\delta q}{r}.
\end{equation}
Together with Eq.~\eqref{eq:rp_charge_perturbations}, this implies
\begin{equation}
\begin{gathered}
\Delta_{\!L}m=-4\pi r^2p_r\xi,\\
\Delta_{\!L}M=0,\qquad \Delta_{\!L}Q=0.
\end{gathered}
\label{eq:rp_mass_charge_conservation}
\end{equation}
The mass statement is a first-order result; the energy carried by
an oscillation is quadratic in its amplitude.

If the metric perturbation itself is reconstructed, the fixed
normalization of the exterior time coordinate sets
$\delta\nu(R)=0$. The interior value of $\delta H(R)$ need not
vanish: the equilibrium derivative of $H$ can jump across a
self-bound surface, and matching must be evaluated at the
displaced boundary. These metric conditions are consistency
relations, not extra shooting conditions on $(\zeta,\eta)$.

\paragraph{Quasi-local response.}

Let us consider two different ways of perturbing the anisotropy
of the same equilibrium solution. In the first case we assume that the
Lagrangian anisotropy is conserved, while in the second case we also
allow the anisotropy to depend on the geometry. In this regard,
quasi-local equations of state are of interest since the anisotropy
can be related to both the material quantities and a compactness
variable in spherical symmetry \cite{horvat}. However, the response
used here has a shell-dependent coefficient and is not the polytropic
prescription studied in Ref.~\cite{horvat}.

Let $\mathcal R$ be the areal radius. We introduce the quantity
\begin{equation}
\mu=1+g^{ab}\nabla_a\mathcal R\nabla_b\mathcal R
=\frac{2m_{\rm MS}}{\mathcal R}.
\label{eq:ql-mu}
\end{equation}
Here $a,b$ refer to the time--radial sector and the sign corresponds
to our $(+---)$ convention. In the static background, $\mu=1-H$.
For a charged configuration,
$m_{\rm MS}=m-q^2/(2r)$; consequently, this geometric compactness
must be distinguished from $2m/r$.

A response proportional to $p_r\mu$, with a finite coefficient,
would force the material anisotropy to vanish at the surface.
Since our equilibria need not satisfy that condition, we consider
\begin{equation}
\begin{aligned}
\Pi&=\Lambda(s)(\rho+p_r)\mu,\\
\Lambda(s)&=\frac{\Pi_0(s)}{w_0(s)\mu_0(s)}.
\end{aligned}
\label{eq:ql-law}
\end{equation}
The material label is advected, $\Delta_{\!L}s=0$. Note that $w(R)=4\mathcal B$ for our self-bound solution. Thus we
can determine $\Lambda$ at the surface even though $p_r(R)=0$.
At the centre,
$\Pi=\Pi_2r^2+\mathcal{O}(r^4)$ and $\mu=\mu_2r^2+\mathcal{O}(r^4)$, giving
\begin{equation}
\Lambda(0)=\frac{\Pi_2}{w_c\mu_2}.
\end{equation}

Note that Eq.~\eqref{eq:ql-law} gives exactly the original
anisotropy at equilibrium. During the motion the coefficient of each
shell remains fixed, but the enthalpy and the compactness variable can
change. It is in this sense that we use the law as an effective
constitutive prescription. The sign of $\Lambda(s)$ may change, and
this quantity is neither a positive elastic modulus nor a coefficient
obtained from the microscopic properties of quark matter. Moreover,
we determine $\Lambda(s)$ separately for each equilibrium, so that
we do not necessarily have a sequence described by one universal
material equation of state.

Keeping the same bag relation and frozen-charge assumption,
the metric constraint and background identities give
\begin{align}
\Delta_{\!L}\mu&=-\delta H-\xi H'=-2Hv\xi,\\
\Delta_{\!L}w&=4\eta.
\end{align}
The anisotropic response is therefore
\begin{align}
\Delta_{\!L}\Pi
&=\frac{4\Pi}{w}\eta-\frac{2\Pi Hv}{\mu}\xi,
\label{eq:ql-lagrangian}\\
\delta\Pi
&=\frac{4\Pi}{w}\eta
-\left(\Pi'+\frac{2\Pi Hv}{\mu}\right)\xi.
\label{eq:ql-eulerian}
\end{align}
Although $\mu$ vanishes at the centre, $\Pi/\mu$ has a regular
limit. Numerically, the common factor $r^2$ is cancelled before
evaluating this ratio, avoiding subtraction of nearly equal
quantities in $1-H$.

With this response the pulsation equations become
\begin{align}
\zeta'&=A_1\zeta-A_2\eta,\\
\eta'&=(B_0^{\rm ql}+\omega^2B_\omega)\zeta
+B_1^{\rm ql}\eta,
\end{align}
where $A_1$, $A_2$, and $B_\omega$ are unchanged and
\begin{align}
B_0^{\rm ql}&=B_0-\frac{4\Pi Hv}{\mu},\\
B_1^{\rm ql}&=-v-\frac{4\pi rw}{H}+\frac{2\Pi}{rw}.
\label{eq:ql-coefficients}
\end{align}
Here $B_0$ is the background expression in
Eq.~\eqref{eq:rp_Bzero}, which contains no $\chi$.

Note that the condition on the material radial traction is still
$\eta(R)=0$, without requiring $\Delta_{\!L}\Pi(R)=0$:
\begin{equation}
\Delta_{\!L}\Pi(R)
=-\frac{2\Pi(R)H(R)v(R)}{\mu(R)}\,\xi(R).
\end{equation}
Imposing frozen surface anisotropy in addition would generally
overconstrain this model.

\paragraph{General linear response and separation of material and geometric effects.}

For the class of real, instantaneous algebraic closures considered
here, a general local algebraic Lagrangian response can be written as
\begin{equation}
\Delta_{\!L}\Pi=h(r)\eta+g(r)\xi,
\label{eq:general-response}
\end{equation}
where $h$ is dimensionless and $g$ has dimensions of pressure per
length. Smooth central profiles with $h=\mathcal{O}(r^2)$ even and $g=\mathcal{O}(r)$ odd
guarantee $\Delta_{\!L}\Pi=\mathcal{O}(r^2)$ for a regular displacement. This
class does not include independent dynamical internal variables,
frequency-dependent response, or spatially nonlocal transport laws.
Using $\delta\Pi=h\eta+g r\zeta-r\zeta\Pi'$ in
Eq.~\eqref{eq:rp_unclosed_pressure} gives
\begin{align}
 B_0^{(h,g)}&=B_0+2g,\\
 B_1^{(h,g)}&=B_{1\mathrm F}+\frac{2h}{r},\\
 B_{1\mathrm F}&=-v-\frac{4\pi rw}{H}-\frac{6\Pi}{rw}.
\label{eq:general-B}
\end{align}
The first displacement equation and the traction boundary condition
are independent of $(h,g)$. The density-response closure has
$h=3\chi$, $g=0$, while the quasi-local closure has
$h=4\Pi/w$ and $g=-2\Pi Hv/\mu$.

To isolate the two terms in the latter closure, introduce the
following effective constitutive extension about a reference star:
\begin{equation}
\Pi(\rho,\mu,s)=\Pi_0(s)
\left[\frac{w}{w_0(s)}\right]^{\alpha}
\left[\frac{\mu}{\mu_0(s)}\right]^{\gamma}.
\label{eq:two-response-law}
\end{equation}
The real dimensionless coefficients $\alpha$ and $\gamma$ are
independent; the ratios are positive in a sufficiently small
neighbourhood of each noncentral shell in the reference equilibrium.
At the centre the common quadratic factors in $\mu$ and $\mu_0$
are understood through their regular limits. This construction is
local to the reference configuration, not a universal microscopic
constitutive law. Since $\Delta_{\!L}s=0$, it follows that
\begin{align}
 h&=\frac{4\alpha\Pi}{w}, &
 g&=-\frac{2\gamma\Pi Hv}{\mu}.
\label{eq:two-response-coeff}
\end{align}
In particular, $(\alpha,\gamma)=(0,0),(1,0),(0,1),(1,1)$ give
frozen, enthalpy-only, geometry-only and full quasi-local responses,
respectively. The coefficients are well behaved at the centre because
$\Pi/\mu$ is finite there. The enthalpy-only limit agrees with the
shellwise enthalpy prescription studied for neutral stars in
Ref.~\cite{santana_radial2026}. The two-parameter construction makes
it possible to change the tangential response while keeping the
metric, material profiles and electromagnetic configuration fixed.

For central initialization with Eq.~\eqref{eq:general-response},
write $h=h_2r^2+\mathcal{O}(r^4)$ and $g=g_1r+\mathcal{O}(r^3)$. Relative to the
frozen-response coefficients in Sect.~\ref{sec:spectral_formulation},
$b_{01}$ and $b_{11}$ acquire $2g_1$ and $2h_2$, respectively.
For Eq.~\eqref{eq:two-response-coeff},
$h_2=4\alpha\Pi_2/w_c$ and $g_1=-2\gamma\Pi_2v_1/\mu_2$.
No additional central or surface condition is required.

\subsection{Local material energy and integrability}
\label{sec:energy-integrability}

So far we have considered algebraic responses of the form given by
Eq.~\eqref{eq:general-response}. Let us now see under which conditions
such a response can be obtained from a local material energy. If $n$
is the conserved particle density, we define, at fixed material label $s$,
\begin{equation}
 N=\ln(n/n_0),\qquad L=\ln(\mathcal R/\mathcal R_0),
\end{equation}
where $\mathcal R$ is the instantaneous areal radius of a noncentral
material shell and $\mathcal R_0=r$ is its reference value. Thus
$\Delta_L L=\xi/r$. These are two independent spherical deformation
variables; the centre is treated by the regular limit. Assume a smooth
local material energy density $\rho(N,L,s)$, excluding electromagnetic
energy, with the finite spherical work relation
\begin{equation}
 d\rho=w\,dN-2\Pi\,dL\quad(ds=0).
 \label{eq:finite-work-v4}
\end{equation}
Its linearization agrees with Eq.~\eqref{eq:rp_anisotropic_work}.
We assume the radial bag relation holds in a neighbourhood of the
reference state, with $\mathcal B$ fixed during the deformation.
Consequently $\rho_N=w=4(\rho-\mathcal B)/3$ and $\rho_L=-2\Pi$.
Now, from the equality of the mixed derivatives of $\rho$ we obtain
\begin{equation}
 \Pi_N=\frac43\Pi.
\end{equation}
At fixed $L$, $\eta=\Delta_L\rho/3=w\Delta_LN/3$.
Comparing with Eq.~\eqref{eq:general-response} yields the necessary
linear integrability condition
\begin{equation}
 h=\frac{4\Pi}{w}.
 \label{eq:integrability-v4}
\end{equation}
It selects $\alpha=1$ in Eq.~\eqref{eq:two-response-coeff}, but does
not fix $g$. In particular the frozen response and generic density
response are useful effective comparisons, not in general realizations
of this restricted two-variable energy model. This conclusion does not
exclude models with additional internal variables or a different radial
stress law. Relativistic elasticity supplies a broader framework for
material energies and characteristic speeds
\cite{carter1972,beig2003,karlovini2003,karlovini2004,alho2022,alho2024,alho2024scale}.
It is also of interest that a nonzero shear modulus can arise in
crystalline colour-superconducting quark matter \cite{mannarelli2007}.
This motivates the consideration of a strain-dependent matter sector;
it does not determine the particular material energy introduced below.

In order to show that this condition is sufficient at linear order, we
define $U_0(s)=\rho_0(s)-\mathcal B=3w_0(s)/4>0$ and consider
\begin{equation}
 \rho=\mathcal B+U_0(s)\exp\left[
 \frac43N+A(s)L+\frac12 D(s)L^2\right].
 \label{eq:energy-v4}
\end{equation}
The radial stress $p_r=\rho_N-\rho$ obeys the bag relation identically;
$\Pi=-\rho_L/2$. With
\begin{equation}
 A=-\frac{2\Pi_0}{U_0},\qquad D=-\frac{2r g}{U_0},
 \label{eq:energy-coeff-v4}
\end{equation}
the reference stresses are exactly reproduced, and at $N=L=0$,
\begin{equation}
 \Delta_L\Pi=\frac{4\Pi_0}{w_0}\eta
             -\frac{U_0D}{2r}\xi.
\end{equation}
Here $A,D=\mathcal{O}(r^2)$ at the centre under the response regularity
assumptions. The charge attached to each shell is independent of this
material energy and is still conserved. The energy construction matches
the specified linear response, not necessarily its finite nonlinear
quasi-local extension in Eq.~\eqref{eq:two-response-law}.

We can also study the Hessian of the energy density with respect to
the logarithmic variables just defined. At the reference state we obtain
\begin{equation}
 \begin{aligned}
 \nabla^2_{N,L}\rho&=U_0
 \begin{pmatrix}16/9&4A/3\\4A/3&A^2+D\end{pmatrix},\\
 \det\nabla^2_{N,L}\rho&=\frac{16}{9}U_0^2D.
 \end{aligned}
 \label{eq:hessian-v4}
\end{equation}
It is positive definite at noncentral shells if $D>0$ ($g<0$),
positive semidefinite for $D=0$, and indefinite if $D<0$.
This is a coordinate-dependent convexity check on the energy density,
not a full elasticity, strong-ellipticity or material stability
criterion; in particular it is not a test of all shear modes or of the
Hessian of energy per reference volume. The quasi-local $g$ can change
sign in the star and need not pass even this restricted check. We
therefore distinguish energy integrability from positivity of this
Hessian, and exhibit a separate positive-Hessian example below.

\section{Spectral formulation and numerical method}
\label{sec:spectral_formulation}

Once the conditions at the centre and at the surface have been
provided, the first-order system permits us to determine the radial
spectrum. Let us write the corresponding spectral problem without
assuming a sequence of equilibria described by a single universal
material law. From the first equation we have
\begin{equation}
\eta=\frac{A_1\zeta-\zeta'}{A_2},
\end{equation}
and therefore
\begin{equation}
\zeta''+\mathcal P\zeta'
+(\mathcal Q+\omega^2\mathcal S)\zeta=0,
\label{eq:rp_second_order}
\end{equation}
where
\begin{align}
\mathcal P&=-A_1-B_1-\frac{A_2'}{A_2},
\label{eq:rp_P}\\
\mathcal Q&=A_2B_0+B_1A_1-A_1'
+A_1\frac{A_2'}{A_2},
\label{eq:rp_Q}\\
\mathcal S&=A_2B_\omega=\frac3{He^\nu}.
\label{eq:rp_S}
\end{align}
For Eq.~\eqref{eq:general-response} the first-derivative coefficient
is
\begin{equation}
\mathcal P=\frac4r+\frac{w'}w+\frac{8\Pi}{rw}
 +\frac{4\pi rw}{H}-\frac{2h}{r}.
\end{equation}
Accordingly, the integrating factor for the general response is
\begin{equation}
\mathcal I=r^4w\exp\!\left[\int_0^r\left(
\frac{8\Pi}{uw}+\frac{4\pi uw}{H}-\frac{2h}{u}\right)du\right],
\label{eq:general-I}
\end{equation}
where the integrand is evaluated at $u$. The regularity conditions
on $h$ and $g$ preserve the central indicial exponents and the
same Robin condition. The geometric response modifies the potential
without changing the weight at fixed $h$.

For the density-response family,
\begin{equation}
\mathcal P=
\frac4r+\frac{w'}w+\frac{8\Pi}{rw}
+\frac{4\pi rw}{H}-\frac{6\chi}{r}.
\label{eq:rp_Pexplicit}
\end{equation}

We can introduce the positive integrating factor
\begin{equation}
\begin{aligned}
\mathcal I(r)&=r^4w(r)\exp[J(r)],\\
J(r)&=\int_0^r
\left[
\frac{8\Pi(u)}{uw(u)}
+\frac{4\pi uw(u)}{H(u)}
-\frac{6\chi(u)}u
\right]du,
\end{aligned}
\label{eq:rp_integrating_factor}
\end{equation}
up to an arbitrary positive multiplicative constant.
The integral is regular at the centre because
$\Pi=\mathcal{O}(r^2)$ and $\chi=\mathcal{O}(r^2)$.

Equation~\eqref{eq:rp_second_order} becomes
\begin{equation}
-(\mathcal I\zeta')'+\mathcal V\zeta
=\omega^2\mathcal W\zeta,
\label{eq:rp_SL}
\end{equation}
with
\begin{equation}
\mathcal V=-\mathcal I\mathcal Q,
\qquad
\mathcal W=\frac{3\mathcal I}{He^\nu}>0.
\label{eq:rp_SLcoefficients}
\end{equation}
The surface condition is the eigenvalue-independent Robin
condition
\begin{equation}
\zeta'(R)=A_1(R)\zeta(R).
\label{eq:rp_robin}
\end{equation}

For the quasi-local response, the same construction applies after
replacing $B_0,B_1$ by $B_0^{\rm ql},B_1^{\rm ql}$. In this case,
\begin{align}
\mathcal P_{\rm ql}
&=\frac4r+\frac{w'}w+\frac{4\pi rw}{H},\\
\mathcal I_{\rm ql}
&=r^4w
\exp\left[
\int_0^r\frac{4\pi u w(u)}{H(u)}\,du
\right].
\label{eq:ql-integrating-factor}
\end{align}
The weight remains positive whenever $H,w,e^\nu>0$, and the
surface Robin condition is unchanged.

Near the centre, $\mathcal I\sim w_cr^4$ and
$\mathcal W\sim3w_ce^{-\nu_c}r^4$. The two leading behaviours are
a regular constant solution and a singular solution proportional
to $r^{-3}$. The latter has $\xi\propto r^{-2}$ and is not square
integrable with weight $\mathcal W$, so it is excluded.
In particular $\int_0^\epsilon\mathcal W r^{-6}dr$ diverges, so the
centre is limit-point. To specify the self-adjoint realization, use the
Liouville variables
\begin{equation}
 X=\int_0^r\sqrt{\mathcal W/\mathcal I}\,du,\qquad
 F=(\mathcal I\mathcal W)^{1/4},\quad \psi=F\zeta.
\end{equation}
The equation becomes
\begin{equation}
 -\psi_{XX}+\left(\frac{\mathcal V}{\mathcal W}
             +\frac{F_{XX}}{F}\right)\psi=\omega^2\psi.
\end{equation}
For smooth even equilibrium profiles and the stated smooth response
coefficients, $\mathcal Q=\mathcal{O}(1)$ (the central $r^{-2}$ terms cancel),
$X\propto r+\mathcal{O}(r^3)$ and $F\propto X^2[1+\mathcal{O}(X^2)]$.
Thus the transformed potential is $2/X^2+\mathcal{O}(1)$, and the transformed
surface condition is the real Robin condition
$\psi_X=(F_X/F+A_1\sqrt{\mathcal I/\mathcal W})\psi$ at $R$.
On the finite $X$ interval the associated semibounded closed quadratic
form has compact resolvent (the form domain embeds compactly in
$L^2$). Equivalently the operator domain consists of weighted
square-integrable functions with locally absolutely continuous
$\zeta,\mathcal I\zeta'$ and square-integrable differential expression,
subject to the surface Robin condition; no independent condition is
imposed at the limit-point endpoint. This justifies the discrete
simple spectrum and the minimax comparisons below (see Ref.~\cite{zettl2005} for the general spectral theory).

Let us now consider the propagation of the radial perturbation.
From Eq.~\eqref{eq:rp_second_order} the principal part of the
time-dependent equation reads
$\partial_r^2\zeta-3(He^\nu)^{-1}\partial_t^2\zeta$.
Using $d\ell=dr/\sqrt H$ and $d\tau=e^{\nu/2}dt$, we find that the
local radial characteristic speed is $c/\sqrt3$. Note that this speed
does not depend on $h,g$. The result follows from the instantaneous
response and comoving-charge assumptions, and does not establish the
causality of nonradial elastic waves or the hyperbolicity of a complete
three-dimensional material model. In particular, a spherical energy
does not specify all the elastic wave speeds of a general relativistic
solid \cite{karlovini2003,alho2024}.

For a fixed background and response, the eigenvalues can be
ordered as
\begin{equation}
\omega_0^2<\omega_1^2<\omega_2^2<\cdots,
\end{equation}
with the fundamental displacement having no node in $0<r<R$.
Distinct eigenfunctions satisfy
\begin{equation}
\int_0^R\mathcal W\zeta_m\zeta_n\,dr=0,
\qquad m\ne n.
\label{eq:rp_orthogonality}
\end{equation}
These statements apply to one fixed operator; eigenfunctions
obtained for different $\kappa$, different backgrounds, or
different closures need not be mutually orthogonal.

Integrating by parts we obtain
\begin{equation}
\omega_n^2=
\frac{
\displaystyle
\int_0^R
[\mathcal I(\zeta_n')^2+\mathcal V\zeta_n^2]\,dr
-\mathcal I(R)A_1(R)\zeta_n(R)^2}
{\displaystyle\int_0^R\mathcal W\zeta_n^2\,dr}.
\label{eq:rp_rayleigh}
\end{equation}
The surface term must be retained because the self-bound boundary
does not generally make $\mathcal I(R)$ vanish. Evaluating this
expression with a computed eigenfunction provides a check
independent of the surface shooting residual.

\paragraph{An equivalent derivative-free quadratic form.}
A useful alternative to Eq.~\eqref{eq:rp_rayleigh} follows from
$\mathcal I'/\mathcal I=\mathcal P$ and Eq.~\eqref{eq:rp_Q}.
Completing the square and integrating the cross term gives
\begin{equation}
\mathcal R[z]=
\frac{\int_0^R\mathcal I[(z'-A_1z)^2-A_2B_0z^2]dr}
{\int_0^R\mathcal Wz^2dr}.
\label{eq:square-rayleigh-v3}
\end{equation}
Here $B_0$ includes the chosen geometric response $2g$.
Indeed, the cross term in the square produces
$-[\mathcal I A_1z^2]_0^R$, precisely the surface term of the original
quadratic form; the central contribution vanishes for regular $z$.
The remaining bulk coefficient is
$A_1'+\mathcal P A_1+A_1^2-A_2B_0=-\mathcal Q$.
Equation~\eqref{eq:square-rayleigh-v3} is not an omission of the
surface term but an algebraically equivalent representation. It
avoids numerical differentiation of the equilibrium coefficients
and directly supplies an independent Galerkin assembly.

With the time dependence $e^{i\omega t}$, the configuration is
stable against the radial perturbations considered when $\omega_0^2>0$.
If $\omega_0^2=0$ the fundamental mode is marginal, and for
$\omega_0^2<0$ there is an exponentially growing mode. Throughout this
work these statements refer to the effective anisotropy response and
comoving charge. We do not consider stability against nonradial,
dissipative or composition-changing perturbations.

\paragraph{Spectral sensitivity to the anisotropy response.}

The dependence of Sturm--Liouville eigenvalues on the coefficients
of the problem has been studied in general in Ref.~\cite{kong1997}.
Here we express this dependence directly in terms of the two
anisotropy-response coefficients.
At fixed equilibrium, let $t$ denote a real constitutive parameter
(not the time coordinate) on which $h$ and $g$ depend smoothly.
Write $\lambda_n=\omega_n^2$ and denote partial derivatives with
respect to $t$ by a subscript $t$. The endpoints, $A_1,A_2$ and
$\mathcal S$ remain fixed. Differentiating
Eq.~\eqref{eq:rp_second_order} along a simple eigenvalue branch,
multiplying by $\mathcal I\zeta_n$ and integrating, gives
\begin{align}
\frac{d\lambda_n}{dt}
&=-\frac{\int_0^R\mathcal I\zeta_n
 (\mathcal P_t\zeta_n'+\mathcal Q_t\zeta_n)dr}
 {\int_0^R\mathcal W\zeta_n^2dr}.
\label{eq:sensitivity-general}
\end{align}
Indeed, the differentiated eigenfunction satisfies the same
homogeneous Robin condition; the bilinear boundary term vanishes
there and at the regular centre. Thus the formula accounts for the
parameter dependence of the integrating factor and weight without
holding them artificially fixed in a Rayleigh-quotient derivative.
Using Eqs.~\eqref{eq:rp_P} and \eqref{eq:rp_Q}, with
$\mathcal P_t=-2h_t/r$ and
$\mathcal Q_t=2A_2g_t+2A_1h_t/r$, yields the equivalent identity
\begin{equation}
\frac{d\lambda_n}{dt}=
-\frac{2\int_0^R\mathcal I A_2\zeta_n
 [h_t\eta_n/r+g_t\zeta_n]dr}
 {\int_0^R\mathcal W\zeta_n^2dr}.
\label{eq:sensitivity-hg}
\end{equation}
For the density-response parameter $\kappa$, this reduces to
\begin{equation}
\frac{d\lambda_n}{d\kappa}=-\frac{18}{R^2}
\frac{\int_0^R(\mathcal I/w)\zeta_n\eta_n\,dr}
 {\int_0^R\mathcal W\zeta_n^2dr}.
\label{eq:sensitivity-kappa}
\end{equation}
For the two independent responses in Eq.~\eqref{eq:two-response-law},
\begin{align}
\frac{\partial\lambda_n}{\partial\alpha}
&=-24\frac{\int_0^R\frac{\mathcal I\Pi}{r^2w^2}
\zeta_n\eta_n\,dr}{\int_0^R\mathcal W\zeta_n^2dr},\\
\frac{\partial\lambda_n}{\partial\gamma}
&=12\frac{\int_0^R\frac{\mathcal I\Pi Hv}{rw\mu}
\zeta_n^2\,dr}{\int_0^R\mathcal W\zeta_n^2dr}.
\label{eq:sensitivity-ag}
\end{align}
All expressions are normalization independent. The signs are not
universally prescribed by the static energy inequalities. For
example, if $\Pi\leq0$ throughout a star with $Hv/\mu>0$, the
geometric derivative is nonpositive. In the present family, where
the anisotropy need not have a definite sign across the interior,
the integrated expressions rather than local signs determine the
spectral changes. Likewise, a nodeless fundamental $\zeta_0>0$
with $\eta_0\leq0$ gives a nonnegative $\kappa$ derivative;
we do not assume this pressure-perturbation sign universally.

\paragraph{Finite spectral comparison and bounds.}
We now compare two finite constitutive changes, denoted A and B, on
one fixed equilibrium. Let $\delta h=h_B-h_A$, $\delta g=g_B-g_A$,
and $\lambda_j=\omega_{0,j}^2$. Normalize the two fundamental
modes to have positive central displacement, so $\zeta_j>0$.
Subtract the two second-order equations, using the A operator
and the B eigenfunction. The changes are
$\delta\mathcal P=-2\delta h/r$ and
$\delta\mathcal Q=2A_2\delta g+2A_1\delta h/r$.
Multiply by $\mathcal I_A\zeta_A$ and integrate, using the shared
Robin condition and the regular centre. The Lagrange boundary
bilinear form vanishes at both endpoints. One obtains the exact
identity
\begin{equation}
\lambda_B-\lambda_A=
-\frac{2\int_0^R\mathcal I_A A_2\zeta_A
 (\delta h\,\eta_B/r+\delta g\,\zeta_B)dr}
 {\int_0^R\mathcal W_A\zeta_A\zeta_Bdr}.
\label{eq:finite-comparison-v3}
\end{equation}
This does not assume infinitesimal changes or equal integrating
factors. For example, if $\delta h\,\eta_B/r+\delta g\,\zeta_B\geq0$
throughout the interior, then $\lambda_B\leq\lambda_A$, with strict
inequality if the integrand has a strict sign on a set of positive
measure. This sufficient condition involves the B mode.

Another useful comparison can be obtained by interchanging the
reference operator in Eq.~\eqref{eq:finite-comparison-v3}. Define a local
shift using \emph{only} the reference A fundamental mode,
\begin{equation}
 D_A(r)=-\frac{2}{B_\omega}
 \left(\frac{\delta h\,\eta_A}{r\zeta_A}+\delta g\right).
\label{eq:local-shift-v3}
\end{equation}
The regularity hypotheses ensure that $D_A$ has a finite central
limit; $\zeta_A$ does not vanish at the surface, since the Robin
condition would otherwise imply a trivial solution. The interchanged
identity expresses the eigenvalue shift as a positive weighted mean:
\begin{equation}
 \lambda_B-\lambda_A=
 \frac{\int_0^R\mathcal W_B\zeta_B\zeta_A D_A\,dr}
 {\int_0^R\mathcal W_B\zeta_B\zeta_A\,dr}.
\end{equation}
It follows that
\begin{equation}
\inf_{[0,R]} D_A\leq\lambda_B-\lambda_A
\leq\sup_{[0,R]}D_A.
\label{eq:finite-bound-v3}
\end{equation}
This is a bound on the unknown fundamental eigenvalue of B from the
reference A eigenfunction and the specified coefficient differences.
It applies even when the integrating factors differ. For instance,
$D_A\leq0$ suffices to order the two fundamental eigenvalues without
solving for the B eigenfunction. A strictly negative upper bound on
$\lambda_A+D_A$ is sufficient for instability of B. The opposite
strict lower bound establishes radial stability of B within the
specified model. The converse need not hold. Moreover, to use these inequalities
as rigorous bounds we must control the extrema of $D_A$ over the
whole interval, rather than only at the sampled radii.

It is worth mentioning that the bound obtained in this way is
related to the classical Barta-type comparison for the principal
eigenvalue \cite{barta1937}. Here we have expressed it in terms of
the material response coefficients of the relativistic pulsation
problem, rather than introducing a new general spectral principle.

Let us now consider the case $h_A=h_B$, for which we can compare
all the modes. The integrating factors
and weights may then be chosen identical, and the potential
changes by $-2\mathcal I A_2\delta g$. The quadratic-form domains
and the Robin term remain unchanged. The minimax principle therefore
implies, for every radial mode index $n$,
\begin{equation}
\begin{aligned}
 \inf_{[0,R]}\!\left(-\frac{2\delta g}{B_\omega}\right)
 &\leq\omega_{n,B}^2-\omega_{n,A}^2\\
 &\leq\sup_{[0,R]}\!\left(-\frac{2\delta g}{B_\omega}\right).
\end{aligned}
\label{eq:all-mode-bound-v3}
\end{equation}
In particular, $\delta g\geq0$ implies
$\omega_{n,B}^2\leq\omega_{n,A}^2$ for all $n$.
Note that we have kept $h$ fixed in deriving this result. In our
quasi-local prescription, $g=-2\gamma\Pi Hv/\mu$, and $\Pi$ need not
have the same sign at all radii. Consequently, ordering the values of
$\gamma$ need not order the spectra throughout the equilibrium family. The exact identities
remain valid even in that case. The bounds and identities compare
specified linear response models and do not constrain which of them
is realized by microscopic matter.

As a particular example, we can obtain an exact shift of the
whole spectrum. For a
fixed $h$, take $g_B=g_A+\sigma B_\omega/2$ with a constant
$\sigma$ of dimensions inverse length squared. The added response
satisfies $g_B-g_A=\mathcal{O}(r)$ at the regular centre and leaves the
static configuration and radial traction condition unchanged. In
the first-order system it changes $B_0$ by $\sigma B_\omega$,
so that every eigenfunction is unchanged and
\begin{equation}
\omega_{n,B}^2=\omega_{n,A}^2-\sigma.
\label{eq:exact-shift-v3}
\end{equation}
The same conclusion follows because the change of potential is
exactly $-\sigma\mathcal W$. At the level of the unrestricted
regular effective response class this construction can translate the
entire radial spectrum by a prescribed constant without changing
the static profiles. We use this example to see how much freedom remains in the radial
spectrum before imposing further physical conditions on the tangential
response. We have not derived this prescription from microscopic
quark matter.

\paragraph{Central initialization.}

In order to integrate from the vicinity of the centre, where the
coefficients contain terms proportional to $1/r$, let us expand the
background functions as follows:
\begin{align}
p_r&=p_c+p_2r^2+\mathcal{O}(r^4),\\
w&=w_c+w_2r^2+\mathcal{O}(r^4),\\
\Pi&=\Pi_2r^2+\mathcal{O}(r^4),\\
v&=v_1r+\mathcal{O}(r^3),\\
\chi&=\chi_2r^2+\mathcal{O}(r^4),\\
\nu&=\nu_c+v_1r^2+\mathcal{O}(r^4).
\label{eq:rp_background_series}
\end{align}
The coefficients are defined without factorials.
The radial bag relation implies $w_2=4p_2$, while
$\chi_2=\kappa/R^2$.

From the exact solution we obtain
\begin{align}
8\pi a^2\rho_c&=3+2\beta,\\
8\pi a^2p_c&=1-\frac{2\beta}{3},\\
8\pi a^2w_c&=4+\frac{4\beta}{3},\\
e^{\nu_c}&=b^2,\qquad v_1=\frac1{a^2},\\
8\pi a^4p_2&=-\frac{15+5\beta-3\varepsilon}{6},\\
8\pi a^4\Pi_2&=-\frac{3+\beta+15\varepsilon}{6}.
\label{eq:rp_exact_central_coefficients}
\end{align}
For the perturbations,
\begin{equation}
\begin{aligned}
\zeta&=\zeta_c+\zeta_2r^2+\mathcal{O}(r^4),\\
\eta&=-w_c\zeta_c+\eta_2r^2+\mathcal{O}(r^4).
\end{aligned}
\label{eq:rp_mode_series}
\end{equation}

For the density-response closure, define
\begin{align}
a_1&=v_1-\frac{2\Pi_2}{w_c},\\
b_{\omega1}&=w_ce^{-\nu_c},\\
b_{01}&=-8p_2-8\pi w_cp_c+2\Pi_2,\\
b_{11}&=-v_1-4\pi w_c+6\chi_2-\frac{6\Pi_2}{w_c}.
\label{eq:rp_series_auxiliary}
\end{align}
Substitution into the first-order equations gives
\begin{align}
\eta_2
&=\frac{\zeta_c}{2}
(\omega^2b_{\omega1}+b_{01}-w_cb_{11}),
\label{eq:rp_eta2}\\
\zeta_2
&=\frac15\left[
\left(a_1-\frac{3w_2}{w_c}\right)\zeta_c
-\frac{3\eta_2}{w_c}
\right].
\label{eq:rp_zeta2}
\end{align}

For the quasi-local response, let
$\mu=\mu_2r^2+\mathcal{O}(r^4)$, where
\begin{equation}
\mu_2=\frac{1+2\beta/3}{a^2}.
\end{equation}
Using $\zeta_c=1$, define
\begin{align}
k_1&=-8p_2-8\pi w_cp_c+2\Pi_2
-\frac{4\Pi_2v_1}{\mu_2},\\
\ell_1&=-v_1-4\pi w_c+\frac{2\Pi_2}{w_c}.
\end{align}
The corresponding coefficients are
\begin{align}
\eta_2&=\frac{\omega^2w_ce^{-\nu_c}+k_1-w_c\ell_1}{2},\\
\zeta_2&=\frac15\left[
v_1-\frac{2\Pi_2}{w_c}
-\frac{3w_2}{w_c}-\frac{3\eta_2}{w_c}
\right].
\end{align}
These expressions supply trial-frequency-dependent initial values
at a small positive radius $r_0$. We check the effect of starting the integration at a finite radius
by repeating the calculation with smaller values of $r_0$.

For a given value of $\omega^2$, we integrate up to $r=R$ and
calculate the signed residual
\begin{equation}
\mathcal R_{\rm s}(\omega^2)
=\frac{\eta(R;\omega^2)}{w_c\zeta_c}
\label{eq:rp_shooting_residual}
\end{equation}
whose zeros give the eigenvalues. We consider both signs of
$\omega^2$ and identify the fundamental mode by the absence of
interior nodes.

For numerical conditioning, we use
\begin{equation}
\begin{gathered}
x=\frac ra,\qquad
\widehat\rho=8\pi a^2\rho,\qquad
\widehat p_i=8\pi a^2p_i,\\
\widehat\eta=8\pi a^2\eta,\qquad
\Omega^2=a^2\omega^2.
\end{gathered}
\label{eq:rp_dimensionless_variables}
\end{equation}
The dimensionless first-order system is
\begin{align}
\frac{d\zeta}{dx}
&=aA_1\zeta-\frac{A_2}{8\pi a}\widehat\eta,\\
\frac{d\widehat\eta}{dx}
&=(8\pi a^3B_0+8\pi a\Omega^2B_\omega)\zeta
+aB_1\widehat\eta.
\label{eq:rp_dimensionless_system}
\end{align}
The dimensional coefficients are evaluated at $r=ax$; the
quasi-local calculation uses its corresponding $B$ coefficients.

Once a physical value of $\mathcal B$ is fixed,
\begin{equation}
a=\sqrt{\frac{\beta}{8\pi\mathcal B}}
\end{equation}
sets the length scale in geometrized units. Restoring $c$,
\begin{equation}
f_n=\frac{c}{2\pi a}\sqrt{\Omega_n^2}
\end{equation}
for a stable mode, whereas an unstable fundamental mode has
growth time
\begin{equation}
\tau_{\rm grow}=\frac{a}{c\sqrt{-\Omega_0^2}}.
\label{eq:rp_frequency_conversion}
\end{equation}
Both refer to the exterior time normalization. If the bag
parameter is supplied as a physical energy density, it is first
converted using
$\mathcal B_{\rm geom}=G\mathcal B_{\rm phys}/c^4$.

The implemented checks include background identities,
reconstructed primitive-force residuals, surface residuals,
node counts, weighted orthogonality, and the Rayleigh quotient.
An independent Galerkin discretization retains the surface
Robin term. Marginal curves are located from $\Omega_0^2=0$,
rather than from mass extrema along an arbitrary parameter path.
The full numerical prescription is given in \ref{app:reproduce}.
Such a path can change charge, surface anisotropy, and effective
material stratification simultaneously. The importance of
controlling these assumptions is also evident in studies of
anisotropic strange stars with nonzero surface anisotropy
\cite{anisostability}.

\section{Numerical validation and radial-mode results}
\label{sec:numerical_results}

In this section we study the radial modes of the configurations
introduced above. First we reproduce two reference models in order
to check the perturbation equations. Subsequently, we analyse the
charged anisotropic family using two numerical methods. We retain
negative squared frequencies in both calculations, since they describe
unstable modes.

We use $y=(R/a)^2$, $\Omega_n^2=a^2\omega_n^2$, and
\begin{equation}
f_Q=\frac{\varepsilon}{\varepsilon_{\max}(y)},
\qquad 0\leq f_Q\leq1.
\label{eq:results_charge_fraction}
\end{equation}
At fixed $y$, $(Q/R)/(Q/R)_{\max}=\sqrt{f_Q}$; hence $f_Q$
is a normalized squared-charge parameter, not a linear fraction
of the maximal charge. The dimensionless quantity $f_Q$ parametrizes the charge amplitude
and is not an oscillation frequency.

In order to obtain the eigenvalues in their proper order, we introduce
a continuous phase variable. With $h=\eta/w_c$,
$\zeta=\mathcal A\cos\theta$, and
$h=\mathcal A\sin\theta$, the phase equation is
\begin{equation}
\begin{aligned}
\theta'={}&
\frac{B_0+\omega^2B_\omega}{w_c}\cos^2\theta\\
&+(B_1-A_1)\sin\theta\cos\theta
+A_2w_c\sin^2\theta.
\end{aligned}
\label{eq:results_phase}
\end{equation}
The central series fixes its initial value, which approaches
$-\pi/4$ as the starting radius tends to zero. Roots of
$\theta(R)=n\pi$ are bracketed on both sides of $\omega^2=0$.
Each mode is then reconstructed with the original two-variable
system, and its node count and surface pressure residual are
checked independently. We integrate using an adaptive
Dormand--Prince method of order eight, with relative tolerance $2\times10^{-9}$ in the surveys,
$2\times10^{-11}$ for refined reference eigenvalues and
$2\times10^{-12}$ for the final residual checks.

\paragraph{Independent validation.}
The computation of ordered radial spectra and their comparison by
different methods has a long history; see Refs.~\cite{bardeen1966,kokkotas2001,gondek1999}
for examples in relativistic stars.

Let us first consider the charged perfect-fluid model. We solve the
isotropic structure equations with
$\mathcal B=60\,\mathrm{MeV\,fm^{-3}}$ and the cubic charge
prescription of Ref.~\cite{chargedstability}. The six maximum-mass
configurations tabulated there are reproduced with relative
differences below $6.2\times10^{-4}$ in mass and
$1.1\times10^{-3}$ in radius.

For the mode comparison, four readings from its published
frequency plot give angular frequencies of approximately
$33.4$, $22.0$, $34.8$, and $23.8$ in units of
$10^3\,\mathrm{s}^{-1}$. Our values are $33.432$, $22.036$,
$34.681$, and $23.969$. These comparisons are consistent with a
conservative graphical reading tolerance of
$0.7\times10^3\,\mathrm{s}^{-1}$; they should not be interpreted
as a high-precision comparison with unavailable original
frequency tables. The angular frequency used in that plot must
also be distinguished from $f=\omega/(2\pi)$.

\begin{figure}[tbp]
\centering
\includegraphics[width=\linewidth]{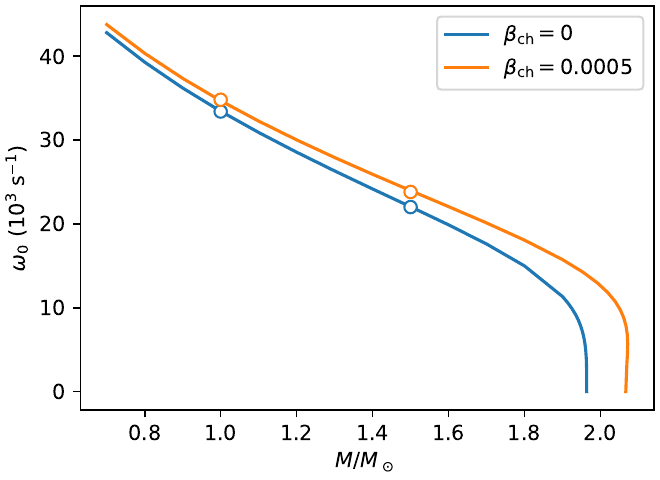}
\caption{Independent charged perfect-fluid benchmark. Solid curves
are calculated here; open symbols are approximate readings of
Fig.~5 of Ref.~\cite{chargedstability}, with a conservative graphical
reading tolerance. The charge-law coefficient $\beta_{\rm ch}$ is
expressed in $M_\odot\,\mathrm{km^{-3}}$ and is distinct from the
dimensionless bag parameter $\beta$. The ordinate is angular
frequency, not $\omega/(2\pi)$.}
\label{fig:published_benchmark}
\end{figure}

For the neutral perfect-fluid sequence we also checked the maximum
mass and the marginal mode. We obtain central energy densities of
$1155.03410$ and $1155.03405\,\mathrm{MeV\,fm^{-3}}$, respectively.
These values give us a numerical check of the reference calculation.
However, we shall not impose the maximum-mass criterion on the
anisotropic family considered below.

For the exact backgrounds, phase shooting is compared with a
piecewise-linear Galerkin discretization, including the surface
Robin term. Calculations with 100, 200, and 400 elements show the
expected decrease of the eigenvalue differences. For the three
modes examined at $y=1,2,4$, $f_Q=1/2$, and $\kappa=0$, the
largest absolute difference at 400 elements is
$2.3\times10^{-4}$ in $\Omega_n^2$. Tightening the shooting
tolerance and reducing the starting radius from $10^{-4}a$ to
$10^{-5}a$ changes the same eigenvalues by less than
$1.5\times10^{-9}$. The finite-element comparison is therefore
limited by its lower-order spatial discretization.

\begin{figure}[tbp]
\centering
\includegraphics[width=\linewidth]{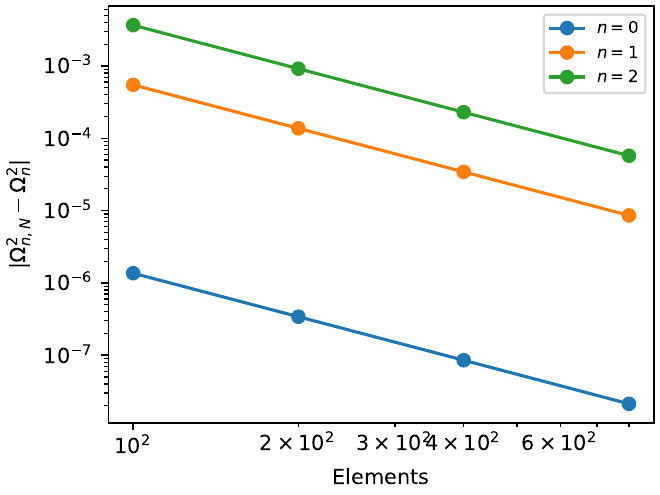}
\caption{Convergence of the independent piecewise-linear Galerkin
calculation towards the shooting eigenvalues for $y=1$,
$f_Q=1/2$, and $\kappa=0$. The surface Robin term is included.}
\label{fig:galerkin_convergence}
\end{figure}

The reconstructed modes also satisfy the primitive force equation,
evaluated using fourth-order centred differences of the dense solution
and independently differentiated analytic equilibrium profiles.
For the nine frozen modes at $y=1,2,4$, the maximum normalized force
residual on $0.01R\leq r\leq0.99R$ is below $1.9\times10^{-10}$,
the surface residual is below $2.3\times10^{-13}$, and the
completed-square Rayleigh quotient agrees within $7.8\times10^{-12}$.
For all 24 tested modes (including $y=1.6$ and both responses), the
maximum normalized weighted overlap between different modes of the same
operator is below $2.1\times10^{-12}$. The expected interior node counts
are recovered. These are complementary numerical diagnostics, not rigorous
error bounds. The residual definitions and numerical prescriptions are
specified in \ref{app:reproduce}.

An external check of the anisotropic terms is obtained by
reproducing the neutral polytropic example of Ref.~\cite{horvat}.
This uses a different equilibrium family:
\begin{equation}
p_r=k\rho^2,\qquad
\Pi=\alpha_{\rm H}p_r\mu,\qquad
\mu=\frac{2m}{r},
\end{equation}
with $k=100\,\mathrm{km}^2$ and $\alpha_{\rm H}=4$.
Here $\rho$ is the energy density, not the baryonic rest-mass
density. During a perturbation the constants are held fixed,
giving
\begin{equation}
\begin{gathered}
c_r^2=2k\rho,\qquad \eta=\Delta_{\!L}p_r,\\
\Delta_{\!L}\Pi
=\alpha_{\rm H}\mu\,\eta-2\alpha_{\rm H}p_rHv\,\xi.
\end{gathered}
\end{equation}
This is the response associated with the published test model;
it is not substituted for either effective response used in
our charged-star comparison.

For this check we generalized the radial equations to variable
$c_r^2$. If
$\Delta_{\!L}\Pi=a_\Pi\eta+b_\Pi\xi$, the neutral system is
\begin{align}
\zeta'&=A\zeta-D\eta,\\
\eta'&=(K+\omega^2J)\zeta+L\eta,
\end{align}
where
\begin{align}
A&=v-\frac3r-\frac{2\Pi}{rw},\\
D&=\frac{1}{rc_r^2w},\qquad
J=\frac{rw}{He^\nu},\\
K&=-4p_r'+rwv^2-\frac{8\pi rw}{H}p_r
+\frac{2\Pi}{r}\nonumber\\
&\quad+4\Pi v-\frac{4\Pi^2}{rw}+2b_\Pi,\\
L&=-v-\frac{4\pi rw}{H}
-\frac{2\Pi}{rc_r^2w}+\frac{2a_\Pi}{r},
\end{align}
with
\begin{equation}
a_\Pi=\alpha_{\rm H}\mu,\qquad
b_\Pi=-2\alpha_{\rm H}p_rHv.
\end{equation}
The notation $a_\Pi,b_\Pi$ avoids confusing the response
coefficients with the length scale $a$ and metric constant $b$
of the exact charged background.

The displacement $u=r^3e^{-\nu/2}\zeta$ allows direct comparison
with the published eigenfunctions. The surface treatment changes for
this benchmark. Both density and $c_r^2$ vanish there, so the endpoint
is singular. We integrate the regular central solution outwards and, from
$R(1-\delta)$, the finite displacement solution inwards with $\eta=0$
at the latter radius. At $R/2$ we match the two solutions by means
of a determinant, since their displacement may have a node there.
The regular-surface asymptotics of the published model give the finite
branch with vanishing traction in the surface limit. To examine the
effect of the cutoffs we use $\delta=10^{-4},10^{-5},10^{-6}$, reducing
the central cutoff simultaneously.

Two independent searches locate the marginal configuration:
maximizing the equilibrium mass and finding a zero-frequency
radial mode. They give central densities differing by a relative
$2.0\times10^{-8}$. At the zero-mode configuration we obtain
$\rho_c=1.872960\times10^{15}\,\mathrm{g\,cm^{-3}}$,
$M=2.148625\,M_\odot$, $R=9.136125\,\mathrm{km}$, and
$2M/R=0.6945635$.

Table~\ref{tab:horvat-benchmark} compares these results with the
approximate values quoted in the caption of Fig.~2 of
Ref.~\cite{horvat}. The limited precision of the published
numbers must be distinguished from convergence of our
implementation. In particular, the mass differs by about
$0.41\%$ from the quoted value, and we do not assign that
difference to rounding alone.

\begin{table}[tbp]
\centering
\caption{Independent reproduction of the anisotropic polytrope
in Fig.~2 of Ref.~\cite{horvat}. Published entries are approximate.
The fundamental mode is located through marginality; the two
overtones are independent spectral predictions.}
\label{tab:horvat-benchmark}
\small
\setlength{\tabcolsep}{3pt}
\begin{tabular}{lrr}
\toprule
Quantity & Published & Calculated\\
\midrule
$\rho_c/(10^{15}\,\mathrm{g\,cm^{-3}})$ & $1.87$ & $1.872960$\\
$M/M_\odot$ & $2.14$ & $2.148625$\\
$R/\mathrm{km}$ & $9.14$ & $9.136125$\\
$2M/R$ & $0.69$ & $0.6945635$\\
$f_0/\mathrm{kHz}$ & $\simeq0$ & $\simeq0$\\
$f_1/\mathrm{kHz}$ & $4.75$ & $4.754036$\\
$f_2/\mathrm{kHz}$ & $6.89$ & $6.890070$\\
\bottomrule
\end{tabular}
\end{table}

The first three eigenfunctions have zero, one, and two interior
nodes. The nonzero frequencies differ from the quoted values by
approximately $0.085\%$ and $0.001\%$, respectively. Moving the
endpoint cutoffs over the tested range changes the first two
overtone eigenvalues by less than
$2.3\times10^{-8}\,\mathrm{km}^{-2}$. A nearby sequence
exhibits a positive fundamental squared frequency below the
marginal central density and a negative one above it.

Together with the mass maximum located independently, these results
allow us to check the anisotropic perturbation equations. Note that
this test and the charged perfect-fluid test concern two different
limits of our equations. Neither is a published benchmark for the
complete charged-anisotropic model or a microscopic justification
of its anisotropy response.

\begin{figure}[tbp]
\centering
\includegraphics[width=\linewidth]{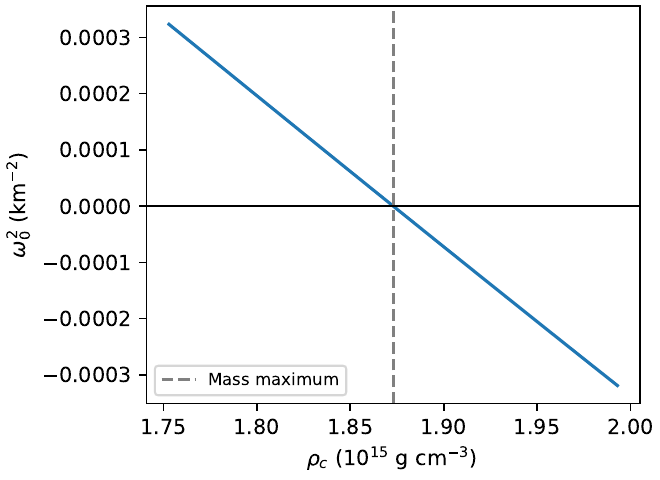}
\caption{Fundamental squared frequency near the marginal
configuration of the published neutral anisotropic polytrope.
The independently located mass maximum agrees with the zero-mode
density to a relative $2.0\times10^{-8}$. This turning-point
comparison applies to this fixed constitutive model and is not
automatically transferred to the calibrated charged-star families.}
\label{fig:horvat-marginal}
\end{figure}

\begin{figure}[tbp]
\centering
\includegraphics[width=\linewidth]{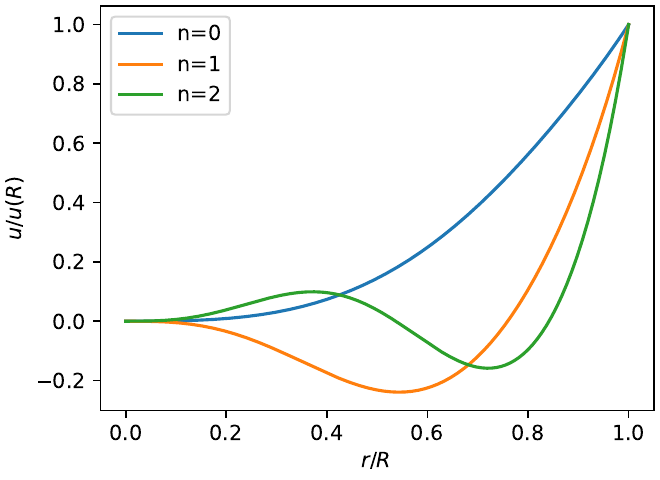}
\caption{First three radial eigenfunctions of the benchmark model. We show
$u=r^2e^{-\nu/2}\xi$ divided by its surface value, rather than
$\zeta=\xi/r$. The fundamental mode and its first two overtones
have zero, one and two interior nodes, respectively. The amplitude
of each linear mode is arbitrary.}
\label{fig:horvat-modes}
\end{figure}

\paragraph{Spectra of the exact charged backgrounds.}

In Table~\ref{tab:selected_modes} we show the first three eigenvalues
for the configurations under consideration. At $y=1$, all three are
positive and the corresponding displacement functions have zero,
one, and two interior nodes. The pressure perturbations approach
zero at the surface while the displacement remains finite.
Note that at $y=2$ the fundamental displacement is smooth and
has no interior nodes, but its squared frequency is negative. The
first two overtones have positive eigenvalues; neither these modes
nor the shape of the displacement establish radial stability.

\begin{table}[tbp]
\centering
\caption{First three radial eigenvalues at $f_Q=1/2$ and
$\kappa=0$. A negative fundamental eigenvalue identifies a radial
instability even when the displayed overtones are oscillatory.}
\label{tab:selected_modes}
\small
\begin{tabular}{cccc}
\toprule
$y$ & $\Omega_0^2$ & $\Omega_1^2$ & $\Omega_2^2$\\
\midrule
$1$ & $0.21097160$ & $2.55038177$ & $6.57724463$\\
$2$ & $-0.03073856$ & $0.65982975$ & $1.88095828$\\
$4$ & $-0.05367778$ & $0.15094952$ & $0.52232259$\\
\bottomrule
\end{tabular}
\end{table}

\begin{figure}[tbp]
\centering
\includegraphics[width=\linewidth]{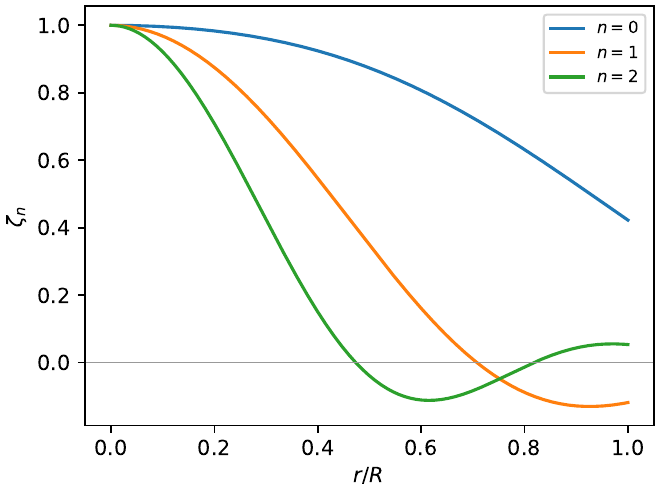}
\caption{Relative-displacement eigenfunctions for $y=1$,
$f_Q=1/2$, and $\kappa=0$, normalized by $\zeta_n(0)=1$.
The first three modes have zero, one, and two interior nodes.}
\label{fig:displacement_stable}
\end{figure}

\begin{figure}[tbp]
\centering
\includegraphics[width=\linewidth]{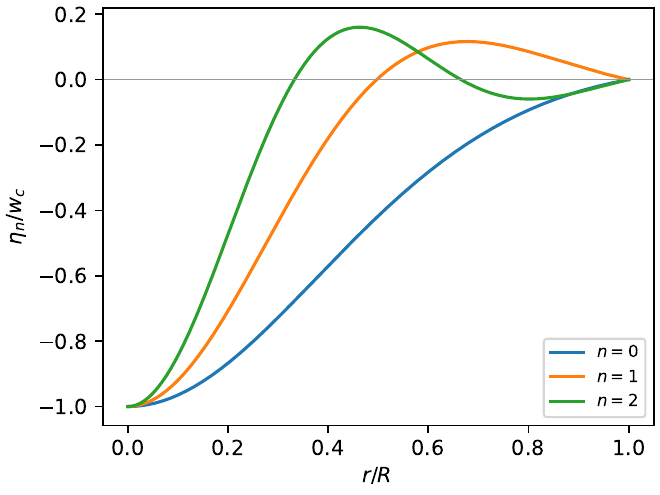}
\caption{Lagrangian radial-pressure perturbations for the modes
in Fig.~\ref{fig:displacement_stable}. The central normalization
gives $\eta(0)/w_c=-1$, and every mode satisfies $\eta(R)=0$.}
\label{fig:pressure_modes}
\end{figure}

\begin{figure}[tbp]
\centering
\includegraphics[width=\linewidth]{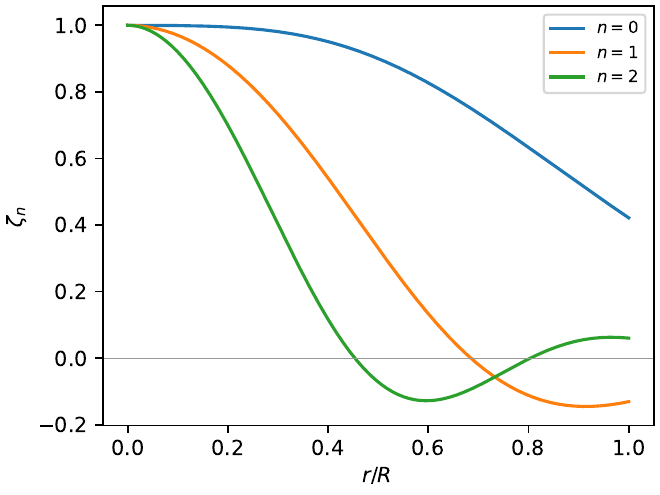}
\caption{Relative-displacement eigenfunctions at $y=2$,
$f_Q=1/2$, and $\kappa=0$. The nodeless fundamental mode is
unstable, with $\Omega_0^2=-0.03073856$, while the first two
overtones have positive squared frequencies.}
\label{fig:displacement_unstable}
\end{figure}

In order to study the influence of charge, we consider 21 values of
$f_Q$ for each of the six branches $y=0.75,1,1.5,2,3,4$. For frozen
Lagrangian anisotropy the fundamental eigenvalue increases with charge
along each sampled branch. Note, however, that the configurations
with $y=0.75,1,1.5$ remain stable, while those with $y=2,3,4$ remain
unstable throughout the sampled charge interval.

In particular, for $y=1$ we obtain $0.20188971$ in the neutral
case and $0.21994846$ at the static charge endpoint. For $y=2$,
the corresponding values are $-0.04284378$ and $-0.01906850$.
Thus in the latter case the increase of charge reduces the magnitude
of the negative dimensionless eigenvalue but is not sufficient to
stabilize the star. To obtain the growth time one must also take into
account the length scale in Eq.~\eqref{eq:rp_frequency_conversion}.

\begin{figure}[tbp]
\centering
\includegraphics[width=\linewidth]{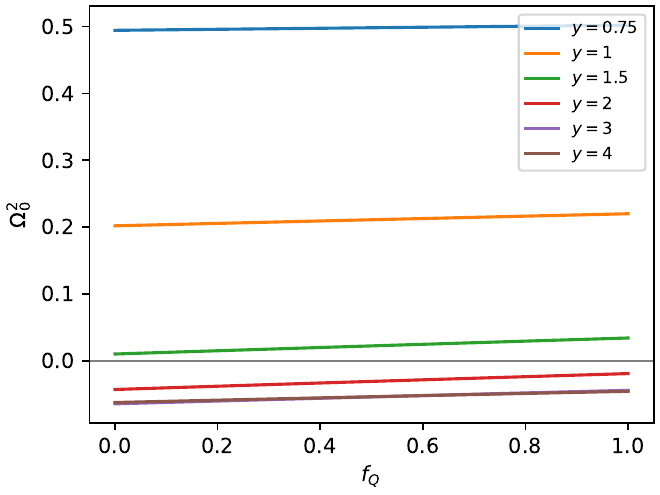}
\caption{Fundamental squared eigenvalue along six equilibrium
branches with $\kappa=0$. Each curve joins 21 independently
evaluated values of the normalized charge parameter. Negative values are retained
explicitly; they are not converted into real oscillation
frequencies.}
\label{fig:charge_modes}
\end{figure}

We also consider 441 equilibrium configurations distributed on a
$21\times21$ grid in $0.75\leq y\leq4$ and $0\leq f_Q\leq1$.
For each configuration the static conditions were checked at 2001
radial points, namely the nonnegativity of the material pressures,
the material and total energy inequalities, and the positivity of the
metric and inertial factors. All the backgrounds satisfy these numerical
checks. However, only 128 of them have $\Omega_0^2>0$, while for 313
we obtain $\Omega_0^2<0$. These numbers refer to the grid and the
response considered, rather than to a statistical population or to an
exact partition of the continuous parameter space.

Now, by solving for the vanishing fundamental eigenvalue at 21
values of $f_Q$, we obtain the marginal curve. The values at $f_Q=0$
and $f_Q=1$ are $y_{\rm crit}=1.560551$ and $y_{\rm crit}=1.753674$,
respectively, with compactnesses $M/R=0.274665$ and $0.296861$. The
sampled stable configurations lie below this curve. Since the metric
and matching parameters vary along the family, these values must not
be interpreted as a universal bound on the compactness.

\begin{figure}[tbp]
\centering
\includegraphics[width=\linewidth]{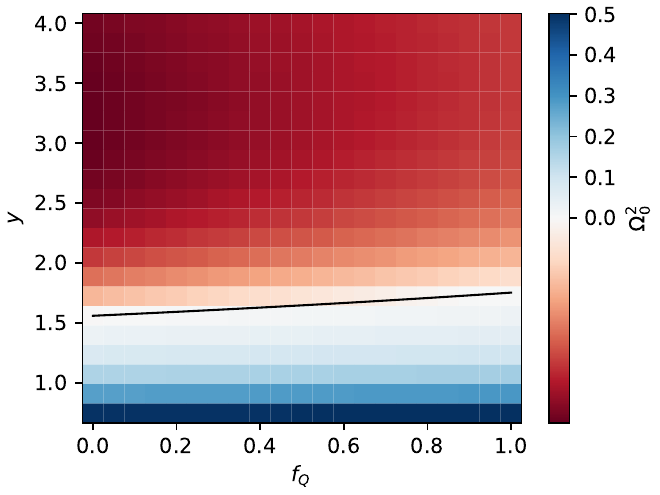}
\caption{Numerical radial-stability map for $\kappa=0$.
Colours represent the fundamental squared eigenvalue on the
$21\times21$ grid, without interpolation of the colour cells.
The solid black curve joins 21 separately located marginal modes.
The classification refers to the frozen-charge,
frozen-Lagrangian-anisotropy model.}
\label{fig:stability_map}
\end{figure}

Let us now consider the influence of the anisotropy response by
varying $\kappa$ without changing the equilibrium. At $f_Q=1/2$
we use 31 values in $-1/3\leq\kappa\leq2/3$ for each of the six
branches. Note that in this interval $1/3+\chi$ lies between zero
and one throughout the star. This is the reason for the exploratory
range, but it is not a criterion for the causality of a complete
anisotropic material theory.

For $y=1,1.5,2,3$ the marginal values of $\kappa$ are
$\kappa_{\rm crit}=-0.319408$, $-0.063176$, $0.136612$, and
$0.456998$, respectively. In particular, the configuration with $y=2$
is unstable for $\kappa=0$ but becomes stable on the sampled side
above $\kappa_{\rm crit}$. On the other hand, the configuration with
$y=1$ has $\Omega_0^2=-0.00823129$ for $\kappa=-1/3$. For $y=0.75$
and $y=4$ we find no change of stability within the response interval:
the former remains stable and the latter unstable. We checked the
results at nonzero $\kappa$ also by the Galerkin method and by evaluating
the force residuals.

\begin{figure}[tbp]
\centering
\includegraphics[width=\linewidth]{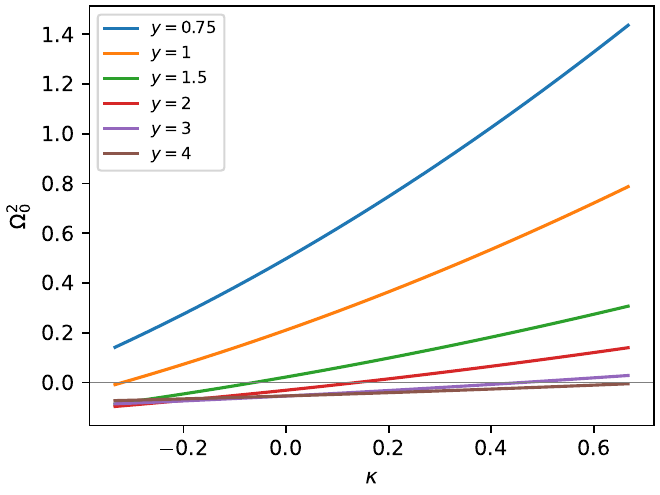}
\caption{Dependence of the fundamental squared eigenvalue on the
effective anisotropy response at $f_Q=1/2$. Each curve uses one
unchanged equilibrium background. Changing $\kappa$ modifies its
dynamical constitutive extension, not its static metric or
pressures.}
\label{fig:response_modes}
\end{figure}

For $\mathcal B=60\,\mathrm{MeV\,fm^{-3}}$, the configuration
with $y=1$ and $f_Q=1/2$ has a radius of $11.0629\,\mathrm{km}$ and
a mass of $1.89515M_\odot$. Its first three frequencies as measured
at infinity are $1.98099$, $6.88768$, and $11.06095\,\mathrm{kHz}$.
On the other hand, for the unstable configurations with $y=2$ and
$y=4$ the fundamental mode is characterized by growth times of
$0.147207$ and $0.0767905\,\mathrm{ms}$, respectively. These are
linear growth times, not the times required for nonlinear collapse.

\begin{figure}[tbp]
\centering
\includegraphics[width=\linewidth]{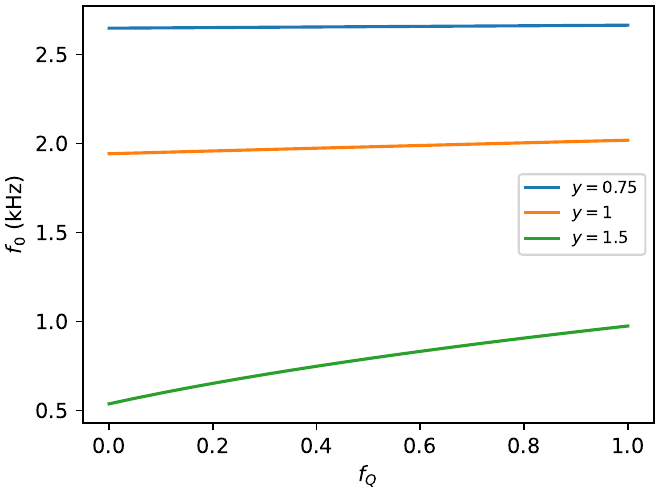}
\caption{Fundamental oscillation frequencies measured at infinity
for three stable sampled branches, using
$\mathcal B=60\,\mathrm{MeV\,fm^{-3}}$ and $\kappa=0$.
The dimensional length scale is adjusted consistently for every
matched configuration.}
\label{fig:physical_frequencies}
\end{figure}

\begin{figure}[tbp]
\centering
\includegraphics[width=\linewidth]{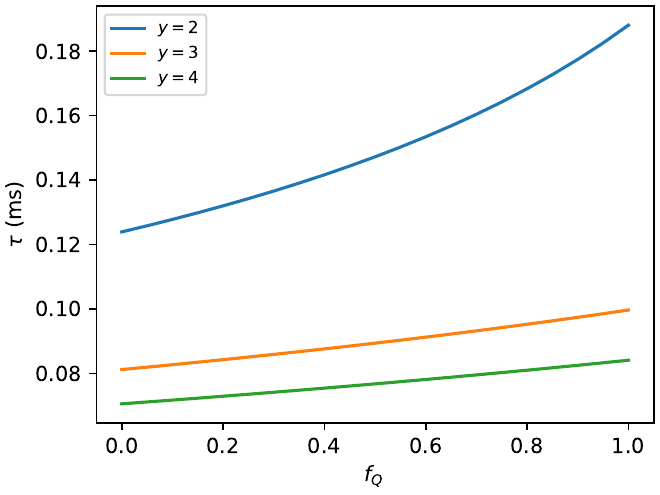}
\caption{Linear fundamental-mode growth times measured at infinity
on the three unstable sampled branches, for
$\mathcal B=60\,\mathrm{MeV\,fm^{-3}}$ and $\kappa=0$.
These e-folding times are not predictions of nonlinear collapse
times.}
\label{fig:instability_times}
\end{figure}

\paragraph{Dependence on the anisotropic response.}

We proceed by comparing the frozen and quasi-local responses. In
this comparison the geometry, the matter and charge profiles, and
the dimensional scale are exactly the same. For $f_Q=0.5$ and $y=1$,
we obtain $\Omega_0^2=0.21097160$ for the frozen anisotropy and
$0.16537832$ for the quasi-local response. Both configurations are
stable against radial perturbations under their respective laws.
Taking $\mathcal B=60\,\mathrm{MeV\,fm^{-3}}$, the corresponding
frequencies are approximately $1.9810$ and $1.7539\,\mathrm{kHz}$.
Note that the difference in frequency is due to the way the matter
responds to the perturbation and not to a change of mass or radius.

The situation is particularly interesting in the vicinity of the
marginal configurations. For $f_Q=0.5$ we find
$y_{\rm crit}=1.6476033$ for frozen anisotropy and
$y_{\rm crit}=1.5469709$ for the quasi-local response. Thus, between
these values there are equilibrium configurations which are stable
under one prescription and unstable under the other. Of course the
energy conditions cannot distinguish the two cases since they are
conditions on the same static matter sector.

\begin{figure}[tbp]
\centering
\includegraphics[width=\linewidth]{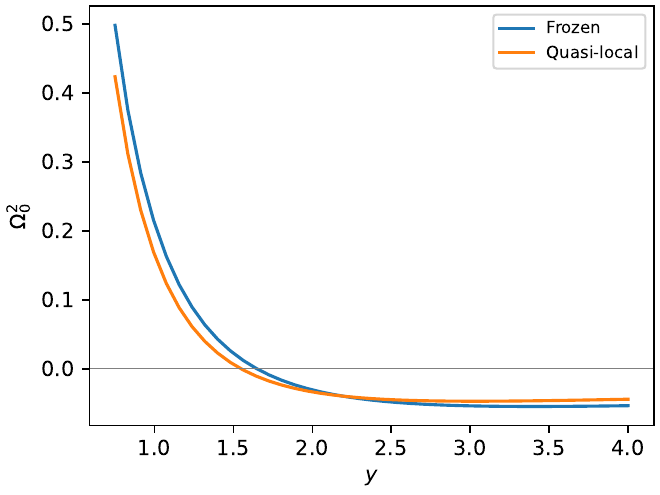}
\caption{Fundamental radial eigenvalue for identical equilibrium
configurations at $f_Q=0.5$, using frozen Lagrangian anisotropy
and the quasi-local response. Negative eigenvalues indicate a
growing radial mode. The curves compare independently calibrated
reference models and do not establish a universal
equation-of-state sequence.}
\label{fig:closure-comparison}
\end{figure}

From the marginal curves we can also see the influence of charge.
As $f_Q$ varies from zero to unity, the frozen-anisotropy threshold
increases from $1.5605514$ to $1.7536742$, whereas for the quasi-local
response it increases from $1.5312212$ to $1.5662801$. Both thresholds
increase in this parametrization, but the change is considerably larger
for the frozen response.

It is worth mentioning that changing $f_Q$ also modifies the matched
equilibrium parameters. We are therefore comparing members of the
charged family and not an electromagnetic correction to a fixed
material structure. Neither marginal curve was obtained by means of
a maximum-mass criterion.

\begin{figure}[tbp]
\centering
\includegraphics[width=\linewidth]{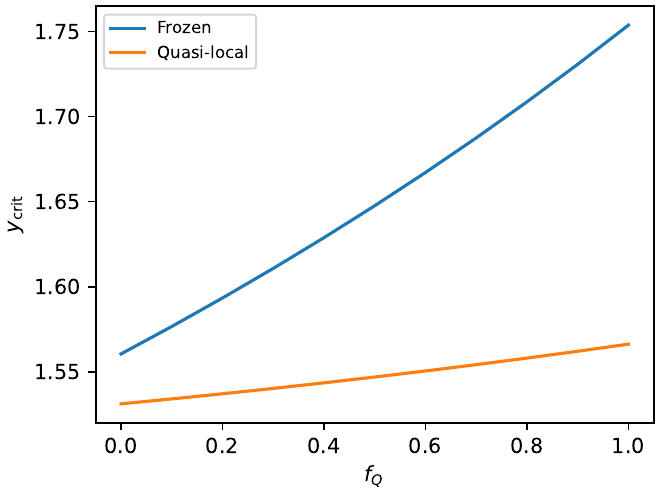}
\caption{Marginal curves obtained by solving for a vanishing
fundamental eigenvalue at eleven values of $f_Q$. The solid lines join the computed marginal points. The equilibrium
solution is the same in both calculations; only the prescription for
its anisotropy during the perturbation differs.}
\label{fig:closure-boundaries}
\end{figure}

For the quasi-local response, the first three eigenfunctions at
$y=1,2,4$ have zero, one and two interior nodes, respectively, as
expected. By refining the shooting tolerance and the central cutoff
we find changes of less than $1.5\times10^{-9}$ in the eigenvalues.
The normalized residual of the primitive force equation is below
$2.6\times10^{-10}$ for $0.01R\leq r\leq0.99R$. The largest absolute
difference between the eigenvalues and the completed-square Rayleigh
quotients is below $6.8\times10^{-12}$. With 400 Galerkin elements
the difference is below $2.4\times10^{-4}$ for the nine modes. These
checks refer to the linear equations, not their microscopic validity.

In order to identify the configurations for which the two responses
give different stability signs, we consider $0.75\leq y\leq4$ and
$0\leq f_Q\leq1$ on a grid of $41\times21=861$ points. For each
configuration we calculate the zero-frequency shooting phase for both
operators. Moreover, we solve for the marginal modes at 21 values of
$f_Q$. In this way the stability of the sampled configurations is not
determined merely by interpolation of a few eigenfrequencies. The
finite grid cannot, however, exclude narrow features between its points.

Of the 861 configurations, 212 are stable for both responses, 617
are unstable for both and 32 have different stability signs. Below the
lower marginal curve both fundamental eigenvalues are positive, while
above the upper curve they are negative. Between these curves we find
that the frozen-anisotropy response is stable and the quasi-local one
is unstable. Throughout this comparison agreement refers only to the
two responses under study, not to every possible material law or to
nonradial and nonlinear perturbations \cite{horvat}.

\begin{figure}[tbp]
\centering
\includegraphics[width=\linewidth]{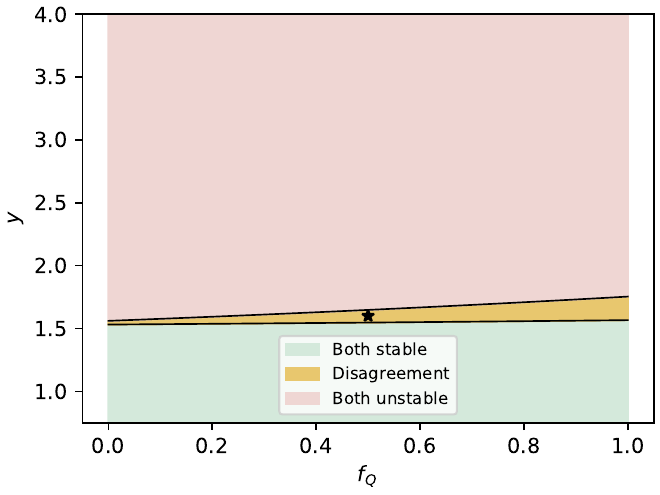}
\caption{Comparison of radial-stability classifications on
identical backgrounds. The lower region is stable under both
responses; the upper region is unstable under both; the
intervening band has different classifications. Solid boundaries
connect marginal configurations computed at 21 values of $f_Q$.
The star marks the configuration examined in detail. Region
fills interpolate the boundaries and are supported by a separate
$41\times21$ sign survey, rather than providing an analytic
certification of the continuous domain.}
\label{fig:agreement-map}
\end{figure}

Let us take a particular configuration within the interval just
found. For $f_Q=0.5$ this interval extends from $y=1.5469709$ to
$y=1.6476033$, and we choose $y=1.6$, where both signs are well
resolved numerically. Note that the metric functions, energy density,
pressures and charge are identical in the two calculations. The radial
bag relation and the assumption of comoving charge are also the same.
Only the Lagrangian perturbation of the anisotropy differs.

For both fundamental modes we use the normalization $\zeta(0)=1$.
A physical perturbation is obtained by multiplying this profile by
a sufficiently small amplitude. Both profiles have no interior nodes;
we are therefore comparing the fundamental modes in the two cases.
For the unstable configuration the time dependence is exponential
(growing or decaying) instead of oscillatory.

\begin{figure}[tbp]
\centering
\includegraphics[width=\linewidth]{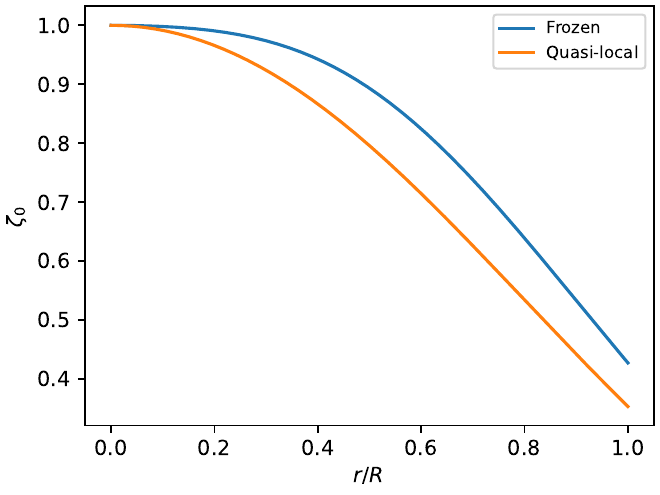}
\caption{Fundamental displacement profiles at $y=1.6$ and
$f_Q=0.5$, with a common central normalization. Both profiles are
nodeless. The frozen response has a positive squared frequency
and the quasi-local response a negative one; the latter curve
is the spatial shape of a growing or decaying radial perturbation.}
\label{fig:disagreement-modes}
\end{figure}

Let us examine the Lagrangian perturbation of the anisotropy for
these two cases. The frozen prescription imposes
$\Delta_{\!L}\Pi=0$, although
$\delta\Pi=-\xi\Pi'$ is generally nonzero. In the quasi-local
model,
\begin{equation}
\Delta_{\!L}\Pi=
\underbrace{\frac{4\Pi}{w}\eta}_{\text{enthalpy response}}
-\underbrace{\frac{2\Pi Hv}{\mu}\xi}_{\text{geometric response}}.
\label{eq:response-decomposition}
\end{equation}
From Eq.~\eqref{eq:response-decomposition} we see that both
contributions are of order $r^2$ near the centre. Since $\eta(R)=0$,
only the geometric term can contribute at the surface. This transverse-stress perturbation is compatible
with vanishing material radial traction.

One should not infer stability directly from the sign of either
term in Eq.~\eqref{eq:response-decomposition}. In fact, the eigenvalue
is determined by the complete quadratic form, including the surface
term, and not by the sign of the anisotropy response at a particular
radius.

\begin{figure}[tbp]
\centering
\includegraphics[width=\linewidth]{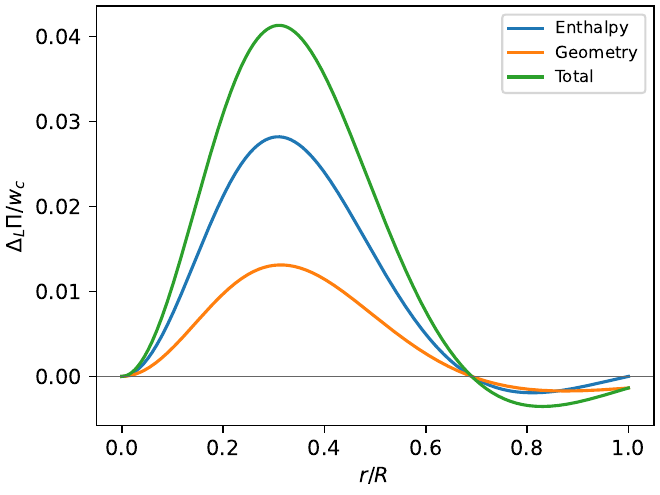}
\caption{Lagrangian anisotropy response of the quasi-local
fundamental mode, decomposed into the two terms of
Eq.~\eqref{eq:response-decomposition} and normalized by $w_c$.
The zero line gives the frozen Lagrangian response.
We normalize the modes by $\zeta(0)=1$, without assigning a
physical amplitude to the displacement.}
\label{fig:anisotropy-response-terms}
\end{figure}

A variational comparison provides a more direct test. Let
$j\in\{\mathrm F,\mathrm Q\}$ denote the frozen and quasi-local
operators, with
\begin{equation}
-(I_j\zeta')'+V_j\zeta=\omega^2W_j\zeta,
\qquad W_j>0.
\end{equation}
For a regular trial displacement $z$, define
\begin{equation}
\mathcal R_j[z]=
\frac{\displaystyle
\int_0^R[I_j(z')^2+V_jz^2]\,dr
-I_j(R)A_1(R)z(R)^2}
{\displaystyle\int_0^RW_jz^2\,dr}.
\label{eq:cross-rayleigh}
\end{equation}
Both responses share $A_1$ and hence the surface condition
$z'(R)=A_1(R)z(R)$. Their quadratic forms nevertheless differ
through $I_j,V_j,W_j$. Omitting the surface Robin contribution
would invalidate the comparison. The small inner-boundary term
is retained on the truncated numerical interval and vanishes
in the regular-centre limit.

Now we use the fundamental eigenfunction of the frozen response,
$z_{\mathrm F}$, as a trial function in both functionals. In this way
we compare the two operators without changing the displacement profile.
Since the fundamental eigenvalue is the minimum of the Rayleigh
quotient, $\mathcal R_{\mathrm Q}[z_{\mathrm F}]<0$ is sufficient to
establish instability for the quasi-local response, even though
$z_{\mathrm F}$ is not its eigenfunction.

For the selected configuration,
\begin{equation}
\begin{aligned}
a^2\omega_{0,\mathrm F}^2&=0.006369995,\\
a^2\omega_{0,\mathrm Q}^2&=-0.006222178.
\end{aligned}
\end{equation}
With $\mathcal B=60\,\mathrm{MeV\,fm^{-3}}$, the former
corresponds to $0.43734\,\mathrm{kHz}$, whereas the latter gives
a growth time $1/|\omega_0|=0.36821\,\mathrm{ms}$.
The common-trial calculation gives
\begin{equation}
\begin{aligned}
a^2\mathcal R_{\mathrm F}[z_{\mathrm F}]&=0.006369995,\\
a^2\mathcal R_{\mathrm Q}[z_{\mathrm F}]&=-0.004958591.
\end{aligned}
\label{eq:negative-trial-test}
\end{equation}
Thus the frozen eigenfunction already supplies a negative trial
value for the quasi-local operator. Allowing the profile to relax
to its own fundamental mode lowers the quotient further to
$-0.006222178$. Conversely,
$a^2\mathcal R_{\mathrm F}[z_{\mathrm Q}]=0.007716054$,
above the frozen operator's own minimum, as required.

In Table~\ref{tab:common-trial} we show the separate contributions
for this trial function. We observe that the positive gradient term
changes very little. However, the potential term becomes more negative
and the positive surface term decreases, so that their sum becomes
negative. Note that these quantities are terms of the chosen
self-adjoint representation, divided by the respective positive weight
integral, and not separately measurable gravitational, electromagnetic
or material energies.

\begin{table}[tbp]
\centering
\caption{Contributions to $a^2\mathcal R_j[z_{\mathrm F}]$ for
the same trial profile at $y=1.6$, $f_Q=0.5$.
Each column uses its own denominator $\int W_jz_{\mathrm F}^2dr$.
The inner-boundary contribution is negligible at the quoted
precision.}
\label{tab:common-trial}
\small
\begin{tabular}{lrr}
\toprule
Contribution & Frozen & Quasi-local\\
\midrule
Gradient & $0.090712316$ & $0.090539632$\\
Potential & $-0.259580364$ & $-0.266402295$\\
Surface & $0.175238042$ & $0.170904073$\\
Total & $0.006369995$ & $-0.004958591$\\
\bottomrule
\end{tabular}
\end{table}

\begin{figure}[tbp]
\centering
\includegraphics[width=\linewidth]{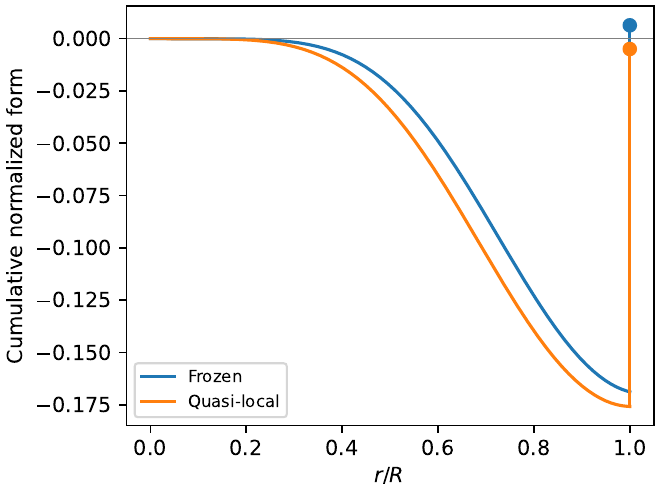}
\caption{Cumulative bulk quadratic forms evaluated on the same
frozen-response fundamental eigenfunction and normalized by
their respective full weight integrals. At $r=R$ the vertical segments represent the addition of the
Robin surface term, and the final markers give the complete
quotients. The change in the plotted ordinate at the surface comes
from this contribution to the variational form, not from a jump in
the displacement.}
\label{fig:common-trial-balance}
\end{figure}

We have checked that the opposite signs in this example are well
resolved numerically. The absolute differences between the shooting
and the 400-element Galerkin eigenvalues are below $4.4\times10^{-8}$.
The normalized residuals of the primitive force equation are below
$6.0\times10^{-11}$ on $0.01R\leq r\leq0.99R$. On reducing the
integration tolerance and starting radius in the phase calculation,
either fundamental eigenvalue changes by less than $1.2\times10^{-9}$.
We use these differences to assess convergence under refinement;
they do not bound the total numerical error rigorously.

\paragraph{Constitutive sensitivity at fixed equilibrium.}

In order to study the two contributions to the anisotropy response
separately, we retain $(y,f_Q)=(1.6,0.5)$ and vary $(\alpha,\gamma)$
in Eq.~\eqref{eq:two-response-law}. We calculate the nodeless mode by
independent dimensionless shooting on a $13\times13$ grid over
$[0,1]^2$. In Table~\ref{tab:response-sensitivity} we show the results
for the four limiting responses and the midpoint. In all five cases
the matter profiles, the radius and the exterior parameters coincide.
We observe that the enthalpy contribution alone is sufficient to make
the fundamental mode unstable, whereas the geometric contribution
alone decreases the eigenvalue without changing its sign. The full
quasi-local response gives the smallest eigenvalue among the four
limiting cases. This ordering refers to the configuration considered.

\begin{table*}[tbp]
\centering
\caption{Fundamental eigenvalue and its response derivatives at
$y=1.6$, $f_Q=0.5$. Derivatives refer to $\Omega_0^2$ at fixed
background, evaluated using Eqs.~\eqref{eq:sensitivity-kappa} and
\eqref{eq:sensitivity-ag}. The $\kappa$ derivative is taken by adding
$3\kappa r^2/R^2$ to $h$ at $\kappa=0$.}
\label{tab:response-sensitivity}
\begin{tabular}{lrrrrr}
\toprule
Response & $(\alpha,\gamma)$ & $\Omega_0^2$ &
$\partial_\alpha\Omega_0^2$ & $\partial_\gamma\Omega_0^2$ &
$\partial_\kappa\Omega_0^2$\\
\midrule
Frozen & $(0,0)$ & $0.006369995$ & $-0.009175657$ & $-0.002572284$ & $0.321532330$\\
Enthalpy & $(1,0)$ & $-0.003050804$ & $-0.009660311$ & $-0.003015228$ & $0.313553884$\\
Geometry & $(0,1)$ & $0.003649186$ & $-0.009624996$ & $-0.002872096$ & $0.316961235$\\
Quasi-local & $(1,1)$ & $-0.006222178$ & $-0.010111627$ & $-0.003330359$ & $0.308763999$\\
Intermediate & $(1/2,1/2)$ & $0.000285711$ & $-0.009645633$ & $-0.002945144$ & $0.315260436$\\
\bottomrule
\end{tabular}
\end{table*}

For the five cases in Table~\ref{tab:response-sensitivity} we also
calculate the derivatives of the eigenvalues by centred differences,
using a step of $10^{-4}$ in the corresponding parameter and a relative
integration tolerance of $2\times10^{-11}$. Comparing with the integral
relations, we find a maximum absolute difference below $3\times10^{-11}$
for the fifteen comparisons. This is a numerical check, not a certified
error bound. Both derivatives with respect to $\alpha$ and $\gamma$
are negative at the 169 points, and the former is larger in magnitude.
A finite grid does not establish this behaviour on the entire continuous
domain. Furthermore, adding the changes due to the two individual
responses to the frozen eigenvalue gives $\Omega_0^2=-0.005771613$,
while the complete response gives $-0.006222178$. The effects are not
additive, since both the eigenfunction and the operator depend on the
response parameters.

\begin{figure}[tbp]
\centering
\includegraphics[width=\linewidth]{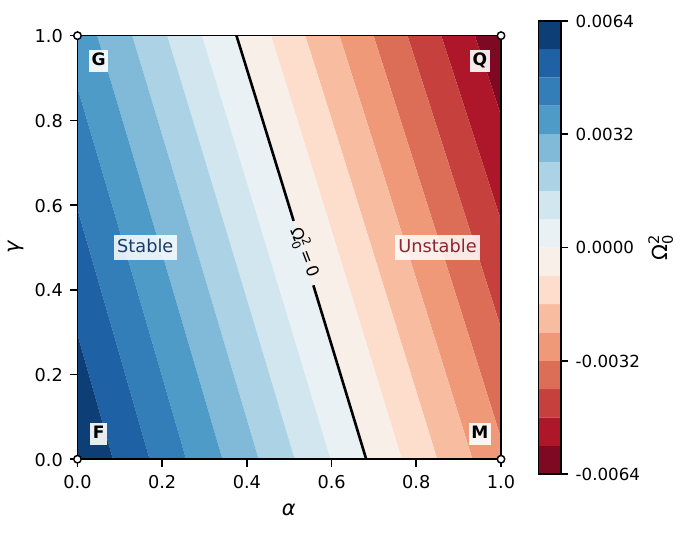}
\caption{Fundamental squared frequency at the fixed equilibrium
$(y,f_Q)=(1.6,0.5)$, calculated at 169 points in the constitutive
plane. The zero contour (black) is interpolated from this grid; it
is not an independently traced marginal curve. Corner markers identify
F (frozen), G (geometric), M (enthalpy) and Q (quasi-local), at
$(0,0)$, $(0,1)$, $(1,0)$ and $(1,1)$, respectively.}
\label{fig:response-plane}
\end{figure}

\paragraph{Finite-comparison and convergence audit.}
For the representative disagreement configuration, the finite
identity~\eqref{eq:finite-comparison-v3} yields the enthalpy and
geometric contributions shown in Table~\ref{tab:finite-comparison-v3}.
In the frozen-to-quasi-local comparison, the material term accounts
for about $76\%$ of the net spectral decrease in this reference
representation. The split depends on the choice of reference
weight and mode; it is not a decomposition into separately
measurable energies. The sum agrees with the directly computed
frequency difference to within $4\times10^{-13}$ in $\Omega^2$.
The identity with B as reference is verified independently as well.
\begin{table}[tbp]
\centering
\caption{Finite change in $\Omega_0^2$ at $(y,f_Q)=(1.6,0.5)$,
using Eq.~\eqref{eq:finite-comparison-v3} with the frozen model F as
reference. M, G and Q denote the enthalpy-only, geometry-only and
complete quasi-local responses.}
\label{tab:finite-comparison-v3}
\small
\setlength{\tabcolsep}{3pt}
\begin{tabular}{lrrr}
\toprule
Change & Material & Geometric & Total\\
\midrule
F to M & $-0.009420799$ & $0$ & $-0.009420799$\\
F to G & $0$ & $-0.002720809$ & $-0.002720809$\\
F to Q & $-0.009578396$ & $-0.003013778$ & $-0.012592173$\\
\bottomrule
\end{tabular}
\end{table}
The completed-square form also gives
$a^2\mathcal R_{\rm M}[\zeta_{\rm F}]=-0.002507900$, independently
certifying a negative fundamental eigenvalue for the enthalpy-only
response within the variational model. This complements the
previous common-trial result for Q. The same calculation gives
$a^2\mathcal R_{\rm Q}[\zeta_{\rm F}]=-0.004958591$ and
$a^2\mathcal R_{\rm F}[\zeta_{\rm Q}]=0.007716054$, reproducing the
original values without differentiating $A_1$.

We additionally repeated the entire 169-point response scan,
including all three spectral derivatives, using the tighter
integration tolerance $2\times10^{-11}$ rather than $2\times10^{-9}$,
central cutoff $x_0=10^{-5}$ rather than $10^{-4}$, and 4801 instead
of 1201 quadrature nodes. We independently repeated the eight
weak-charge marginal pairs using phase shooting. The maximum observed
absolute changes are listed in Table~\ref{tab:extended-convergence-v3}.
These are joint refinement tests, not rigorous error bounds.
For nine representative response-plane points (the Cartesian product
of $\alpha,\gamma=0,1/2,1$), we also vary the central cutoff, quadrature
resolution and integration tolerance separately. At fixed tight
integration tolerance the cutoff change produces a maximum
$\Omega_0^2$ change of $3.53\times10^{-13}$, and changing quadrature
alone gives a maximum sensitivity change of $1.70\times10^{-13}$.
An additional evaluation of the anisotropy as its exact rational
polynomial, with the central zero factored explicitly rather than
using the leading central approximation, changes $\Omega_0^2$ by
less than $1.81\times10^{-14}$ on these nine points. The independent conditioning tests use the exact factored anisotropy
and the refinement prescriptions in \ref{app:reproduce}.
\begin{table}[tbp]
\centering
\caption{Maximum absolute change upon numerical refinement.
The 22 phase eigenvalues include the first three modes of both
closures at $y=1,2,4$, plus four fundamental response choices at
$y=1.6$. All use $f_Q=0.5$.}
\label{tab:extended-convergence-v3}
\small
\begin{tabular}{lr}
\toprule
Quantity & Maximum change\\
\midrule
22 phase eigenvalues & $1.12\times10^{-9}$\\
169 response-plane eigenvalues & $1.16\times10^{-10}$\\
$\partial_\alpha\Omega_0^2$ & $3.15\times10^{-11}$\\
$\partial_\gamma\Omega_0^2$ & $1.92\times10^{-11}$\\
$\partial_\kappa\Omega_0^2$ & $2.83\times10^{-10}$\\
16 weak-charge marginal roots & $2.60\times10^{-10}$\\
\bottomrule
\end{tabular}
\end{table}
A separate piecewise-linear Galerkin solver constructed from
Eq.~\eqref{eq:square-rayleigh-v3} uses five-point Gauss quadrature
per element. For 24 modes (the first three modes for both closures
at $y=1,1.6,2,4$, $f_Q=0.5$), the maximum differences from tight
phase shooting for 100, 200, 400 and 800 elements are
$3.720\times10^{-3}$, $9.300\times10^{-4}$,
$2.325\times10^{-4}$ and $5.812\times10^{-5}$, respectively.
The nearly fourfold reduction upon doubling resolution is consistent
with second-order eigenvalue convergence for these tests. This
independent reconstruction also reproduces the 128 stable points
on the original 441-point frozen map and all three classification
counts on the 861-background comparison grid. The four reported
$\kappa$ thresholds are recovered to their displayed precision.
The sampling grids and root searches used to obtain these results
are specified in \ref{app:reproduce}.

\paragraph{Weak-charge regime and the Schwinger scale.}

The electric field measured in a local static orthonormal frame is
$E_{\rm geom}=q/r^2$, with a maximum at the surface for the prescribed
cubic charge. In SI units \cite{santana_charged2026},
\begin{equation}
 E_{\rm SI}^2(R)=\frac{2\mathcal B_{\rm SI}}{\epsilon_0}
 \frac{\varepsilon y}{\beta(y,\varepsilon)}.
\label{eq:charge-SI}
\end{equation}
A useful scale is $E_{\rm S}=m_e^2c^3/(e\hbar)$, approximately
$1.32\times10^{18}\,\mathrm{V\,m^{-1}}$ \cite{schwinger,kim2006}.
The condition $E_{\rm SI}(R)\leq E_{\rm S}$ amounts to
\begin{equation}
\frac{\varepsilon y}{\beta(y,\varepsilon)}\leq
\frac{\epsilon_0 E_{\rm S}^2}{2\mathcal B_{\rm SI}}.
\end{equation}
We use this inequality to compare the electric field with the
Schwinger scale. Whether the star can retain its charge is a different
question, involving pair production, conduction and screening, none
of which is described by the present equilibrium model. The inequality
therefore does not define a sharp discharge threshold.

In view of the above considerations, let us study the marginal
configurations for small values of $f_Q$. We solve for $\Omega^2=0$
and check that the eigenfunctions have no interior nodes. The
results are shown in Table~\ref{tab:weak-charge}. In order to compare
the electric fields we choose $y_{\rm mid}=(y_{\rm F}+y_{\rm Q})/2$
and use $\mathcal B=60\,\mathrm{MeV\,fm^{-3}}$. For $f_Q=10^{-10}$
we find $E(R)/E_{\rm S}\simeq0.10$ at the midpoint, while the
separation between the marginal values is practically the same as
in the neutral case. In particular, at the midpoint we obtain by
shooting $\Omega_{0,\mathrm F}^2=0.002335081$ and
$\Omega_{0,\mathrm Q}^2=-0.001923068$. Thus the difference in the
stability persists for small electric fields. On the other hand, the
large separation found for $f_Q=0.5$ and $1$ is a classical
strong-field result, and does not imply that such large charges can
be maintained in real stars.

\begin{table*}[tbp]
\centering
\caption{Neutral and weak-charge marginal curves. Here $y_{\rm F}$
and $y_{\rm Q}$ are the respective zeros for the frozen and full
quasi-local responses, and $E_{\rm mid}$ is the field at
$y_{\rm mid}$ for $\mathcal B=60\,\mathrm{MeV\,fm^{-3}}$.
The two large-charge cases are included for comparison.}
\label{tab:weak-charge}
\begin{tabular}{rrrrr}
\toprule
$f_Q$ & $y_{\rm F}$ & $y_{\rm Q}$ & $y_{\rm F}-y_{\rm Q}$ & $E_{\rm mid}/E_{\rm S}$\\
\midrule
$0$ & $1.560551$ & $1.531221$ & $0.029330$ & $0$\\
$10^{-10}$ & $1.560551$ & $1.531221$ & $0.029330$ & $0.1004$\\
$10^{-8}$ & $1.560551$ & $1.531221$ & $0.029330$ & $1.0037$\\
$10^{-6}$ & $1.560552$ & $1.531221$ & $0.029330$ & $10.037$\\
$10^{-4}$ & $1.560567$ & $1.531224$ & $0.029343$ & $100.37$\\
$10^{-2}$ & $1.562137$ & $1.531505$ & $0.030633$ & $1004.1$\\
$0.5$ & $1.647603$ & $1.546971$ & $0.100632$ & $7242.8$\\
$1$ & $1.753674$ & $1.566280$ & $0.187394$ & $10483$\\
\bottomrule
\end{tabular}
\end{table*}

\paragraph{Mass--radius scale and observational context.}

\begin{figure}[tbp]
\centering
\includegraphics[width=\linewidth]{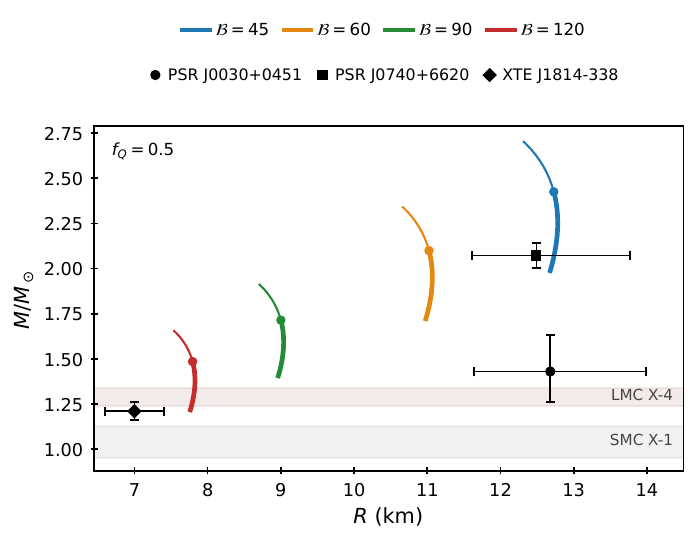}
\caption{Illustrative bag-scale survey at fixed $f_Q=0.5$; $\mathcal B$ is in
$\mathrm{MeV\,fm^{-3}}$. Thick segments are stable under both F and Q;
thin segments are unstable under at least one of them. The dots locate the marginal Q configurations. The observational
points carry the marginal 68\% intervals
\cite{kini2026,salmi2024,kini2024xte}, whereas the horizontal bands
correspond to mass estimates alone \cite{rawls2011}. No joint likelihood is evaluated.}
\label{fig:observational-context}
\end{figure}

In Fig.~\ref{fig:observational-context} we show the mass--radius
curves together with the estimates of mass and equatorial radius for
PSR J0030+0451 \cite{kini2026}, PSR J0740+6620 \cite{salmi2024}
and XTE J1814--338 (constrained-background analysis)
\cite{kini2024xte}. We also show the dynamical mass intervals of
SMC X-1 and LMC X-4 \cite{rawls2011}. The latter do not provide
radii. The error bars correspond to marginal 68\% credible intervals
and not to joint credible contours.

For the theoretical curves we take $\mathcal B=45$, $60$, $90$
and $120\,\mathrm{MeV\,fm^{-3}}$, with $f_Q=0.5$ and
$0.75\leq y\leq4$. The thick lines denote configurations stable
under both responses, the thin lines those unstable under at least
one, and the dots the marginal quasi-local configurations. Note that
the mass and radius are independent of the response prescription in
this comparison, so that we cannot distinguish the two spectra from
these curves alone. The curves illustrate the dimensional scaling,
not a fit or a sequence of a universal microscopic material law.
They belong to the classical strong-field regime and are subject to
the restrictions on the electric field discussed above.

It is worth pointing out that an inferred equatorial radius of a
rotating star is not the same quantity as the areal radius of our
static configuration. Neither rotation, the source-dependent emission
nor the charge effects of our model enter the observational inference
in the manner assumed here. We use the figure only to compare the
dimensional scales, rather than to establish observational agreement
or stability by visual proximity.

\section{Stability with an integrable material response}
\label{sec:integrable-results}

We now go a step further in the study of the stability by imposing
the integrability condition given by Eq.~\eqref{eq:integrability-v4}.
Specifically, we consider $\alpha=1$ and compare the enthalpy response
(M, $\gamma=0$) with the quasi-local response (Q, $\gamma=1$).
Both have $h=4\Pi/w$ and can be obtained, to linear order, from the
material energy in Eq.~\eqref{eq:energy-v4}. The integrating factors
and the surface terms are identical, and the difference between the
operators is due to the term $2g$ in the pressure equation. Note from
Eq.~\eqref{eq:sensitivity-ag} that the geometric sensitivity depends
on a weighted integral of $\Pi Hv/\mu$ and cannot be determined from
the sign of the anisotropy close to the centre alone.

\begin{table*}[tbp]
\centering
\caption{Comparison at fixed enthalpy response. The marginal values of $y$
for M and Q and the squared frequencies at their midpoint are obtained
by phase shooting. We evaluate the electric field for
$\mathcal B=60\,\mathrm{MeV\,fm^{-3}}$; the large-charge results are
classical extrapolations.}
\label{tab:integrable-v4}
\begin{tabular}{rrrrrrr}
\toprule
$f_Q$ & $y_{\rm M}$ & $y_{\rm Q}$ & $y_{\rm mid}$ &
$\Omega_{0,\rm M}^2$ & $\Omega_{0,\rm Q}^2$ & $E/E_{\rm S}$\\
\midrule
$0$ & 1.528314 & 1.531221 & 1.529768 & $-0.000212881$ & $+0.000194674$ & 0\\
$10^{-14}$ & 1.528314 & 1.531221 & 1.529768 & $-0.000212881$ & $+0.000194674$ & $9.95\times10^{-4}$\\
$10^{-10}$ & 1.528314 & 1.531221 & 1.529768 & $-0.000212881$ & $+0.000194674$ & 0.09955\\
0.5 & 1.575451 & 1.546971 & 1.561211 & $+0.001857761$ & $-0.001756379$ & 7118\\
1 & 1.630992 & 1.566280 & 1.598636 & $+0.003700954$ & $-0.003622013$ & 10200\\
\bottomrule
\end{tabular}
\end{table*}

From Table~\ref{tab:integrable-v4} we observe that in the neutral
case the model is unstable for M and stable for Q, while the opposite
occurs for the configuration with $f_Q=0.5$. For each pair the static
matter sector and the radial characteristic speed are the same. To
check these results we used a Galerkin discretization with 400 elements
and obtained $-0.0002128570$ and $+0.0001946919$ for the neutral
case and $+0.0018577837$ and $-0.0017563607$ for $f_Q=0.5$,
respectively. Thus both spectral methods give the same stability signs.
We also checked the primitive equations for 20 modes using analytical
derivatives of the equilibrium profiles and numerical derivatives of
the eigenfunctions. The maximum normalized force and density residuals
are $2.75\times10^{-10}$ and $1.31\times10^{-10}$, and the maximum
normalized residual of the surface pressure is $6.78\times10^{-13}$.
The radial points and the normalization are specified in
\ref{app:reproduce}. These residuals and the refinement checks assess numerical
consistency, rather than providing certified bounds on the errors.

\begin{figure}[tbp]
\centering
\includegraphics[width=\linewidth]{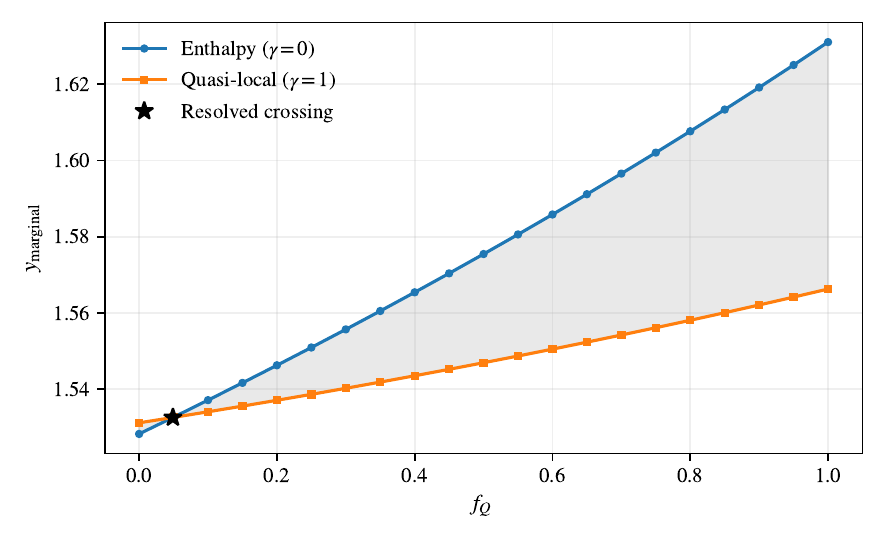}
\caption{Marginal branches of the energy-integrable M and Q responses.
The shaded band is the separation between the sampled branches.
A resolved crossing occurs near $f_Q=0.04906$. Lines interpolate
numerically obtained roots.}
\label{fig:integrable-boundaries-v4}
\end{figure}
\begin{figure}[tbp]
\centering
\includegraphics[width=\linewidth]{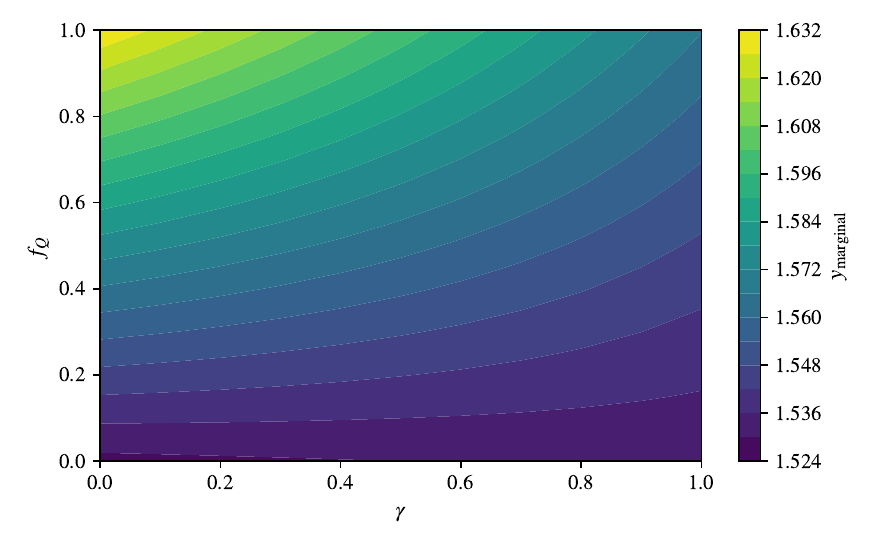}
\caption{Marginal $y$ for fixed $\alpha=1$ across $0\leq\gamma,f_Q\leq1$.
The interpolated colour map represents 231 phase-shooting roots in
the bracket $1.4<y<1.9$, not a proof of global root uniqueness.}
\label{fig:integrable-surface-v4}
\end{figure}

Figures~\ref{fig:integrable-boundaries-v4} and
\ref{fig:integrable-surface-v4} extend this comparison along a grid
of 21 charge parameters and 11 values of $\gamma$. The zero of the
fundamental phase is located in $1.4<y<1.9$ at each point.
Solving for equality of the M and Q branches yields
\begin{equation}
 f_Q^*=0.04905806,\qquad y^*=1.53262361.
\end{equation}
We have thus located a crossing numerically. At each sampled point
we follow one marginal branch in the specified interval; we cannot
exclude other zeros as $y$ varies, nor establish uniqueness of the
crossing on the full continuous parameter domain.

\paragraph{Two positive log-strain Hessians with opposite stability.}
So far we have required integrability of the material energy but
not positivity of its Hessian. Let us examine this additional
condition using Eq.~\eqref{eq:exact-shift-v3}. On the same neutral midpoint of
Table~\ref{tab:integrable-v4}, let $g_\sigma=\sigma B_\omega/2$,
relative to M, with $\sigma<0$. Then
\begin{equation}
 D=-\frac{\sigma r B_\omega}{U_0}>0\qquad(0<r\leq R),
\end{equation}
and $D=\mathcal{O}(r^2)$ at the centre. Both local energies therefore have
positive definite Hessians in $(N,L)$ away from the central coordinate
degeneracy. The exact shift gives
$\Omega_{0,\sigma}^2=\Omega_{0,\rm M}^2-a^2\sigma$.
For $a^2\sigma=-10^{-4}$ and $-5\times10^{-4}$, respectively,
we obtain
\begin{equation}
 \begin{aligned}
 \Omega_{0,\sigma_1}^2&=-0.0001128810,\\
 \Omega_{0,\sigma_2}^2&=+0.0002871190.
 \end{aligned}
\end{equation}
Direct phase integration with the modified coefficient reproduces
both exact shifts to within $5\times10^{-14}$. This is a constructive
counterexample to inferring the global radial spectrum from the
static profiles, the radial sound speed and even the positivity of
this particular local Hessian. It is not evidence that either
energy defines a fully causal three-dimensional material.

\paragraph{Weak charge and pair production.}
The Schwinger scale is not a sharp threshold. In the constant-field,
zero-temperature spinor-QED approximation, the leading pair-production
term per volume and time is
\begin{equation}
 \mathcal W_{\rm S}\simeq\frac{c}{4\pi^3\lambda_e^4}
 \left(\frac{E}{E_{\rm S}}\right)^2
 \exp\left(-\frac{\pi E_{\rm S}}{E}\right),
\end{equation}
where $\lambda_e=\hbar/(m_ec)$ \cite{schwinger}. At $E=0.1E_{\rm S}$
this idealized rate is about $2.5\times10^{40}\,\mathrm{m^{-3}s^{-1}}$.
The field $E/E_{\rm S}\simeq9.95\times10^{-4}$ in the $f_Q=10^{-14}$
example instead has exponential suppression of order $\exp(-3156)$,
and the stability disagreement is unchanged to the displayed accuracy.
Neither the idealized vacuum rate nor the radial eigenvalues determine
charge retention: conduction, screening, finite geometry, pair escape
and backreaction require a separate transport model.

\section{Discussion}
\label{sec:discussion}

In the previous sections we have analysed radial stability for a family
of exact equilibrium configurations. In contrast to comparisons between
stars with different equilibrium anisotropies, here we keep the metric,
the static matter sector, the radial bag relation and the comoving-charge
assumption fixed in each comparison. The resulting differences in the
spectra are due to the dynamical response of the matter sector. The
influence of anisotropy and surface stresses on radial modes has also
been studied in Refs.~\cite{horvat,anisostability,pretel}.

\paragraph{Static acceptability and radial stability.}
Although the backgrounds satisfy the static conditions considered here,
we found for $f_Q=1/2$ and $\kappa=0$ that the configuration with $y=1$
is radially stable, while those with $y=2$ and $y=4$ are unstable.
The nodeless fundamental displacements of the latter describe growing
or decaying perturbations, not stable oscillations. The cracking
criterion and its relation to pressure derivatives \cite{abreu2007}
concern a different perturbation problem and do not replace the radial
spectral criterion. It is also of interest to consider the radial
adiabatic index. From the bag relation we obtain
\begin{equation}
 \Gamma_r p_r=\frac{\rho+p_r}{3},
 \qquad
 \Gamma_r=\frac43+\frac{4\mathcal B}{3p_r},
 \qquad p_r>0.
\end{equation}
Note that $\Gamma_r>4/3$ holds even for backgrounds with negative
fundamental squared frequency. Moreover, $\Gamma_r$ diverges at the
self-bound surface while the product $\Gamma_r p_r$ remains finite.
Neither fact establishes stability: the full relativistic perturbation
problem includes the equilibrium, the stress response and the boundary
conditions \cite{chandrasekhar1964,chandra1964apj,dev2003,horvat,pretel}.

\paragraph{Constitutive response and the surface.}
The freedom in the anisotropic response is particularly relevant near
marginality. For instance, at $y=2$ and $f_Q=1/2$ the frozen response
is unstable, while varying $\kappa$ gives a marginal value of about
$0.136612$ and stability on the sampled side above it. At $y=1$ the
lower end of the response interval instead gives an instability. These
calculations do not select a physical value of $\kappa$. The bound
$0\leq 1/3+\chi\leq1$ alone cannot establish the causality of a theory
with further material degrees of freedom.

In the quasi-local response we use $\Pi=\Lambda(s)w\mu$, inspired by
quasi-local equations of state \cite{horvat}. We use $w$ rather than
$p_r$ since at the surface $p_r(R)=0$ but $w(R)=4\mathcal B$ and the
anisotropy need not vanish. The shell-dependent function $\Lambda(s)$
is an effective constitutive parameter, not a microscopic transport
coefficient or an elastic modulus. Since the radial traction condition
is $\Delta_{\!L}p_r(R)=0$, the self-bound surface gives a Robin
condition and a nonvanishing surface term in the variational problem.
An additional condition of vanishing tangential-pressure perturbation
would in general change the problem. The role of surface anisotropy
in relating marginal modes to equilibrium extrema is also discussed
in Ref.~\cite{anisostability}.

The negative Rayleigh quotients obtained using a common trial
displacement show that the difference between responses is not merely
a change of oscillation frequency. However, the normalized gradient,
potential and surface terms are contributions to a quadratic form,
not independent material, gravitational or electromagnetic energies.
Even where two prescriptions yield the same stability sign, other
responses may give a different result. Imposing the spherical work
relation restricts the material laws under consideration, but does
not supply a complete three-dimensional elastic theory.

\paragraph{Charge and equilibrium sequences.}
For both F and Q we find that the sampled marginal values of $y$
increase with $f_Q$, with a larger increase for F. Note, however,
that changing $f_Q$ at fixed $y$ changes the equilibrium itself; in
particular the mass, central density and total charge are not held fixed. The inferred charge dependence in the perfect-fluid
case likewise depends on the quantities held fixed
\cite{chargedstability}. We therefore do not infer a universal
stabilizing effect of charge.

For the same reason, we determine marginality from $\Omega_0^2=0$
rather than from the maximum of the mass--radius curve. Turning-point
criteria require assumptions about the material law and the conserved
quantities along equilibrium sequences
\cite{sorkin1981,sorkin1982,hadzic2021}. In charged strange stars the
conservation of total charge is relevant \cite{chargedstability};
for anisotropic stars the response and surface stresses must also be
specified \cite{anisostability,pretel}. Indeed, nonlinear evolutions
have shown that the onset of instability can precede the mass maximum
for some anisotropy prescriptions \cite{becerra2026}. Our reference
stratification is calibrated for each equilibrium, so these curves
need not represent a sequence generated by one material law.

\paragraph{Physical scales and limitations.}
At fixed $(y,f_Q)$ the bag parameter fixes the dimensional scale but
not the signs of the eigenvalues. In particular,
\begin{equation}
 M,R\propto\mathcal B^{-1/2},
 \qquad
 f_n\propto\mathcal B^{1/2},
 \qquad
 \tau_{\rm grow}\propto\mathcal B^{-1/2}.
\end{equation}
The mass--radius survey in Sect.~\ref{sec:numerical_results} is therefore
illustrative. It establishes neither the microscopic strange-matter
stability window \cite{farhi} nor statistical agreement with the
observations. The plotted intervals are marginal and the inferred
radii of rotating stars are not the areal radii of our static models.
In addition, equilibrium measurements alone cannot distinguish the
spectra of different responses on the same background.

We have assumed a constant bag parameter, spherical symmetry, small
perturbations and charge conserved in each material shell. The
integrable energy construction does not determine the anisotropy from
microscopic quark matter or guarantee causality outside the radial
sector. The retention of a macroscopic charge in the presence of
transport and discharge remains open; see Refs.~\cite{ray2003,ghezzi2005}
for related charged-fluid models. The intense but localized field of a
bare strange-star electrosphere \cite{usov1998,usov2005} does not justify
our macroscopic net charge. Also, the growth times are linear
e-folding times and do not determine the subsequent nonlinear fate
of the star \cite{pretel,raposo2019,becerra2026}.

It would be interesting in future works to construct a material law
valid along an entire equilibrium sequence and to examine its full
characteristics. Charge transport, rotation, nonradial perturbations
and direct time evolution would then permit a more complete assessment
of the physical applicability of the present results.

\section{Conclusions}
\label{sec:conclusions}

In this work we have studied the influence of the Lagrangian response
of the anisotropy on the radial stability of an exact charged
self-bound solution. By retaining the equilibrium and radial bag
relation in each comparison, we were able to distinguish the effects
of the enthalpy and geometric responses. For $(y,f_Q)=(1.6,0.5)$,
the enthalpy response alone changes the sign of the fundamental
eigenvalue, whereas the geometric response alone does not. We have
obtained differential and finite spectral identities, a comparison
result for all modes at fixed material response, and bounds using a
reference fundamental mode. The completed-square variational form
also establishes instability for the enthalpy-only response without
using its computed eigenfunction. The independent shooting and
Galerkin calculations, reference models and residual checks support
the numerical classifications.

Now, by requiring the existence of a local material energy in
spherical symmetry, we found that $h=4\Pi/w$ while the coefficient
of tangential deformation remains free. Within this restricted
class we obtained opposite stability signs on identical neutral and
charged backgrounds. The M and Q marginal branches cross as the
charge varies, so the geometric response has opposite effects in
the two representative examples. Furthermore, the exact spectral
shift gives two local energies with positive Hessians in the chosen
logarithmic strain variables and the same radial characteristic speed,
although one configuration is stable and the other unstable. The
stability disagreement persists also in the very weak-charge regime,
where the idealized Schwinger rate is exponentially suppressed.

Thus the static matter sector, even when physically acceptable and
supplemented by a fixed radial bag relation and a local integrable
spherical response, does not determine the sign of the fundamental
radial eigenvalue. Further information about the tangential material
response is necessary. This conclusion concerns the linear radial
problem specified here, not the stability or causality of a complete
three-dimensional material theory.

\paragraph{Declaration of AI use.}
The authors acknowledge the use of GPT-6.2 (OpenAI) for English-language editing and assistance in checking symbolic calculations. All mathematical derivations and
scientific results were independently verified by the authors, who take full responsibility for the content of this work.

\appendix
\section{Numerical prescriptions and reproducibility}
\label{app:reproduce}

\subsection{Dimensionless implementation of the exact backgrounds}
Set $x=r/a$, $X_s=\sqrt y$, $z=x^2$, $\lambda=\Omega^2$, and use hats
for material quantities multiplied by $8\pi a^2$. Set
$\varepsilon=f_Q\varepsilon_{\max}(y)$ and compute $\beta,b^2,H$
from Eqs.~\eqref{eq:static-charge-bound}, \eqref{eq:rp_beta_matching},
\eqref{eq:rp_matching} and \eqref{eq:rp_Hexact}. With $d=1+z$,
$H_z=dH/dz$, $V=x/d$, $E_t=b^2d$, and $U=(1-H)/z$, evaluate
\begin{align}
 \widehat p&=-U+2H/d+\varepsilon z,\\
 \widehat w&=4(\widehat p+\beta),\\
 \widehat\Pi&=H(2+z)/d^2+H_z(1+z/d)\\
 &\quad-\varepsilon z-\widehat p,\nonumber\\
 \widehat p_x&=-\widehat w V+2\widehat\Pi/x+6\varepsilon x.
\end{align}
The removable zero in $U$ is evaluated after factoring $z$ out of
$1-H$. For numerical evaluation close to the centre one may use the
following exact factored expression, which also avoids subtracting
nearly equal principal pressures:
\begin{align}
 \widehat\Pi&=\frac{z\sum_{j=0}^{5}c_jz^j}{210(1+z)^5},\\
 c_0&=-35\beta-525\varepsilon-105,\\
 c_1&=21\beta-2709\varepsilon+63,\\
 c_2&=42\beta-5418\varepsilon+126,\\
 c_3&=14\beta-5406\varepsilon+42,\\
 c_4&=-2700\varepsilon,\quad c_5=-540\varepsilon.
\end{align}
The baseline integrations instead use the leading central term
$\widehat\Pi=\pi_2x^2$ for $x<10^{-3}$; the exact expression above
was used in the cancellation test reported in the text.

For a combined linear-response test define
\begin{equation}
 h=4\alpha\widehat\Pi/\widehat w+3\kappa x^2/y,
 \qquad G_x=-2\gamma\widehat\Pi HV/(1-H).
\end{equation}
Here $G_x=8\pi a^3g$, not Newton's constant. Unless indicated
otherwise $\kappa=0$ in the $(\alpha,\gamma)$ family and
$\alpha=\gamma=0$ in the $\kappa$ family. Define
\begin{align}
 A&=V-3/x-2\widehat\Pi/(x\widehat w),\\
 D&=3/(x\widehat w),\qquad J_\omega=x\widehat w/(HE_t),\\
 K_F&=-4\widehat p_x+x\widehat w V^2
 -\frac{x\widehat w}{H}(\widehat p+\varepsilon z)\\
 &\quad+2\widehat\Pi/x+4\widehat\Pi V
 -4\widehat\Pi^2/(x\widehat w),\nonumber\\
 K&=K_F+2G_x,\\
 L&=-V-x\widehat w/(2H)-6\widehat\Pi/(x\widehat w)+2h/x.
\end{align}
Then the two equations to integrate are
\begin{equation}
 \zeta_x=A\zeta-D\widehat\eta,\qquad
 \widehat\eta_x=(K+\lambda J_\omega)\zeta+L\widehat\eta.
 \label{eq:app-system}
\end{equation}
The regular series is initialized with $\zeta_c=1$ and
\begin{align}
 p_c&=1-2\beta/3,\quad W_c=4+4\beta/3,\\
 p_2&=-(15+5\beta-3\varepsilon)/6,\\
 \pi_2&=-(3+\beta+15\varepsilon)/6,\\
 m_2&=1+2\beta/3,\\
 h_2&=4\alpha\pi_2/W_c+3\kappa/y,\quad
 g_1=-2\gamma\pi_2/m_2,\\
 k_1&=-8p_2-W_cp_c+2\pi_2+2g_1,\\
 l_1&=-1-W_c/2-6\pi_2/W_c+2h_2,\\
 e_2&=(\lambda W_c/b^2+k_1-W_cl_1)/2,\\
 z_2&=(1-2\pi_2/W_c-12p_2/W_c-3e_2/W_c)/5.
\end{align}
At $x=x_0$ set $\zeta=1+z_2x_0^2$ and
$\widehat\eta=-W_c+e_2x_0^2$. All coefficients in these equations
are dimensionless. For the spectral-translation test replace $G_x$
by $\bar\sigma J_\omega/2$ at $\alpha=1,\gamma=0$ and
$g_1$ by $\bar\sigma W_c/(2b^2)$, where $\bar\sigma=a^2\sigma$.

\subsection{Ordered shooting, quadrature and Galerkin scheme}
For each trial $\lambda$, initialize the continuous phase using
$\operatorname{atan2}(\widehat\eta/W_c,\zeta)$ and integrate
\begin{align}
 \theta_x={}&(K+\lambda J_\omega)\cos^2\theta/W_c\\
 &+(L-A)\sin\theta\cos\theta+DW_c\sin^2\theta.\nonumber
\end{align}
For mode $n$, the equation to solve is $\theta(X_s)-n\pi=0$.
We begin with the interval $[-0.1,0.1]$, doubling the magnitude of
either endpoint separately as needed until the residuals have opposite
signs. We then use Brent's method with an absolute root tolerance of
$3\times10^{-12}$.
For the fixed-star direct shooting sensitivity calculation the
bracket is $[-0.12,0.12]$ and the root tolerance is
$3\times10^{-13}$, using $\widehat\eta(X_s)/W_c$ as residual and
checking that the mode is nodeless. We integrate with the explicit eighth-order Dormand--Prince method
(DOP853), starting at $x_0=10^{-4}$, with relative tolerance
$2\times10^{-9}$ and absolute tolerance $0.03$ times the relative
one. For refinement we take $x_0=10^{-5}$ and relative tolerance
$2\times10^{-11}$, reducing the latter to $2\times10^{-12}$ for the
primitive residuals and final mode quadratures. Recall that $x_0$
is measured in units of $a$, not $R$.

For the evaluation of the weighted integrals, we introduce an auxiliary scalar
$J$ with $J(x_0)=0$ and
\begin{equation}
 J_x=8\widehat\Pi/(x\widehat w)+x\widehat w/(2H)-2h/x.
\end{equation}
From $J$ we obtain $I=x^4\widehat w\exp(J)$ and $W=3I/(HE_t)$.
The common normalization is immaterial for the quotients. We evaluate
the integrals by composite Simpson quadrature on equally spaced values
of $x$. The grids have 1201 points for the initial sensitivity tests,
4801 for their refinement and the finite comparison, 10001 for the
common-trial and reference-mode tests, and 12001 for the final
Rayleigh and orthogonality checks. For numerical
sensitivity comparisons use centred differences with step $10^{-4}$
in each of $\alpha,\gamma,\kappa$, one at a time. Use
Eqs.~\eqref{eq:sensitivity-kappa}, \eqref{eq:sensitivity-ag} and
\eqref{eq:finite-comparison-v3} for the corresponding integral tests.
For the cumulative form, compute $\zeta_x=A\zeta-D\widehat\eta$
and integrate the gradient and potential terms of
Eq.~\eqref{eq:rp_rayleigh}, keeping its surface contribution separate;
the potential integral can be evaluated by integration by parts as
\begin{align}
 \int_{x_0}^{x} -I\mathcal Q\zeta^2du
 &= [IA\zeta^2]_{x_0}^{x}\\
 &+\int_{x_0}^{x}I\big[(A^2-DK)\zeta^2
 -2A\zeta\zeta_u\big]du.\nonumber
\end{align}
Use the same frozen fundamental eigenfunction for both operators in
this comparison, with each operator's own $I,W,K$.

In the independent Galerkin calculation we take $N$ uniform elements
on $[0,X_s]$ and continuous piecewise-linear nodal functions $\phi_i$.
The generalized eigenproblem is $K_{ij}^{\rm FE}c_j=\lambda M_{ij}c_j$,
where repeated $j$ is summed and
\begin{align}
 K_{ij}^{\rm FE}&=\int I[(\phi_i'-A\phi_i)(\phi_j'-A\phi_j)
 -DK\phi_i\phi_j]dx,\\
 M_{ij}&=\int W\phi_i\phi_j dx.
\end{align}
Evaluate each element by five-point Gauss--Legendre quadrature;
no endpoint is a quadrature node. Integrate $J$ from zero with
$J(0)=0$, relative tolerance $2\times10^{-12}$ and absolute
tolerance $10^{-13}$. Retain all nodal degrees of freedom,
including the surface and centre. The natural boundary condition
is the Robin condition, not a prescribed zero displacement. Scale
both matrices by the diagonal factors $M_{ii}^{-1/2}$ and solve
the symmetric generalized problem for the lowest three eigenvalues.
Use $N=100,200,400,800$. This scheme discretizes the completed-square
form rather than differentiating the numerical integrating factor.

\subsection{Sampling and marginal configurations}
Let $\mathsf L(a,b,N)$ denote $N$ equally spaced points including
both endpoints. Table~\ref{tab:app-grids} specifies the numerical
surveys. The six fixed values of $y$ are
$\{0.75,1,1.5,2,3,4\}$. At fixed charge, marginal points are
found by solving $\theta(X_s;\lambda=0)=0$ in $y\in[1.4,1.9]$,
with absolute root tolerance $10^{-11}$ (or $2\times10^{-11}$ for
the energy-integrable grid). For the four $\kappa$ thresholds use
$y\in\{1,1.5,2,3\}$, $f_Q=0.5$ and the bracket $[-1/3,2/3]$.
Classification is based on the sign of the fundamental eigenvalue;
equivalently $\theta(X_s;0)>0$ indicates instability. At an exact
zero the configuration is marginal. The intersection of the M and Q
branches is obtained by solving $y_{\rm M}(f_Q)-y_{\rm Q}(f_Q)=0$
on $[0,0.1]$ with root tolerance $10^{-10}$, using the refined
integration parameters. The midpoint tests use the arithmetic mean
of the two corresponding marginal values. For the weak-charge
comparison of F and Q use
$f_Q\in\{0,10^{-10},10^{-8},10^{-6},10^{-4},10^{-2},0.5,1\}$;
for M and Q use $\{0,10^{-14},10^{-10},0.5,1\}$.

\begin{table*}[tbp]
\centering
\caption{Exact-background calculation grids. F: frozen; Q: quasi-local;
M: enthalpy-only. All unspecified response coefficients vanish.}
\label{tab:app-grids}
\begin{tabular}{llll}
\toprule
Calculation & $y$ & $f_Q$ & Response / other grid\\
\midrule
Frozen colour map & $\mathsf L(0.75,4,21)$ & $\mathsf L(0,1,21)$ & F\\
Agreement survey & $\mathsf L(0.75,4,41)$ & $\mathsf L(0,1,21)$ & F,Q\\
Charge branches & six fixed values & $\mathsf L(0,1,21)$ & F\\
Density-response branches & six fixed values & $0.5$ & $\kappa\in\mathsf L(-1/3,2/3,31)$\\
Closure comparison & $\mathsf L(0.75,4,41)$ & $0.5$ & F,Q\\
Mode profiles & $1,1.6,2,4$ & $0.5$ & F,Q; $n=0,1,2$\\
Constitutive plane & $1.6$ & $0.5$ & $\alpha,\gamma\in\mathsf L(0,1,13)$\\
F,Q marginal branches & solved & $\mathsf L(0,1,21)$ & F,Q\\
Integrable marginal surface & solved & $\mathsf L(0,1,21)$ & $\alpha=1$, $\gamma\in\mathsf L(0,1,11)$\\
Mass--radius loci & $\mathsf L(0.75,4,241)\cup\{y_{\rm Q}\}$ & $0.5$ & $\mathcal B=45,60,90,120$ MeV fm$^{-3}$\\
\bottomrule
\end{tabular}
\end{table*}
For mode-profile plots, evaluate the dense solution at 1001 equally
spaced points between $x_0=10^{-5}$ and $X_s$. Plot $\zeta$ and
$\widehat\eta/W_c$ against $x/X_s$, with central normalization
$\zeta_c=1$. The anisotropy-response plot uses separately
$h\widehat\eta/W_c$ and $G_x x\zeta/W_c$ for Q. The colour map
uses the computed cells; the response-plane zero contour and the
marginal-branch curves interpolate the sampled values. The 861
classification counts are obtained directly on their own grid, not
by counting pixels in the interpolated figure.

\subsection{Residual checks and rational admissibility}
For primitive residuals reconstruct Eulerian variables from
Eqs.~\eqref{eq:rp_lagrangian_definition}, \eqref{eq:rp_charge_perturbations}
and the metric constraints and primitive force equation of the linear
radial dynamics section. Differentiate
$\zeta,\widehat\eta$ with the centred stencil
\begin{align*}
 F_x(x)\simeq&\frac{8[F(x+d_x)-F(x-d_x)]}{12d_x}
\\ &-\frac{F(x+2d_x)-F(x-2d_x)}{12d_x},
\end{align*}
where $d_x=2\times10^{-5}X_s$ and the dense solution is sampled
at 500 equally spaced points between $0.01X_s$ and $0.99X_s$.
Differentiate the analytic equilibrium profiles exactly. For the
primitive radial-force equation, divide the maximum absolute sum
of its six terms by the maximum over the grid of the sum of their
absolute values. For the density constraint use the maximum absolute
difference divided by the maximum of the sum of the absolute values
of the two sides. At the surface we evaluate $|\widehat\eta(X_s)|/W_c$, and we
count the interior nodes from sign changes of the displacement on
the grid. Dividing each mode by $(\int W\zeta_n^2dx)^{1/2}$, we
calculate the weighted overlaps $|\int W\zeta_n\zeta_m dx|$.

For the exact sign check we first construct the eleven rational
expressions of Table~\ref{tab:bernstein-v3} from the hatted profiles,
with derivatives taken with respect to $z$ at fixed background
parameters. We cancel common rational factors and insert the matching
$\beta$, the endpoint value $\varepsilon=f_Q\varepsilon_{\max}$,
and $z=yt$, in that order. After cancelling common factors again,
we separate the numerator and denominator, choosing their common
sign to make the denominator positive at $t=1/2,y=2$. Finally,
we set $y=(3+13u)/4$, expand both polynomials in powers of $t,u$
and calculate their Bernstein coefficients separately by the formula
in the main text. All these operations use exact fractions.
Every denominator has strictly positive coefficients; the numerator
signs are those reported in Table~\ref{tab:bernstein-v3}. For a
check of the polynomial construction, the numerator bidegrees for
$H$ are $(4,7)$ and $(5,8)$ at $f_Q=0,1$; those for
$\widehat p_t$ are $(5,8)$ and $(6,9)$, respectively. No floating-point
sampling or subdivision is needed for these certificates.

\subsection{Reference-model calculations and physical units}
Use geometrized kilometres in both external benchmarks, with
$G=6.67430\times10^{-11}\,\mathrm{m^3\,kg^{-1}\,s^{-2}}$,
$c=299792458\,\mathrm{m\,s^{-1}}$,
$M_\odot=1.98847\times10^{30}\,\mathrm{kg}$ and
$1\,\mathrm{MeV}=1.602176634\times10^{-13}\,\mathrm{J}$.
Convert energy densities to $\mathrm{km}^{-2}$ by multiplying their
SI values by $10^6G/c^4$, and mass densities by $10^6G/c^2$.
For the charged benchmark use $q=k_qr^3$ with
$k_q=\beta_{\rm ch}(GM_\odot/c^2)$, the solar gravitational length
being expressed in km when $\beta_{\rm ch}$ is tabulated in
$M_\odot\,\mathrm{km}^{-3}$. For Horvat set $q=0$ and use the
polytropic pressure and anisotropy specified in the main text.
The structure equations in both cases are
\begin{align}
 m'&=4\pi r^2\rho+qq'/r,\quad H=1-2m/r+q^2/r^2,\\
 v&=(m+4\pi r^3p_r-q^2/r)/(r^2H),\\
 \rho'&=(-wv+2\Pi/r+qq'/(4\pi r^4))/c_r^2,\\
 \nu'&=2v.
\end{align}
For the polytrope the regularized density equation is
$\rho'=-(1+k\rho)v/(2k)+2\alpha_{\rm H}\rho m/r^2$.
Start at $r=10^{-5}$ km with
$m=4\pi\rho_c r^3/3$, $\rho=\rho_c$, $\nu=0$.
Stop at the first decreasing zero of $\rho-4\mathcal B$ (charged
MIT case) or $\rho$ (polytrope). Integrate with DOP853, relative
tolerance $2\times10^{-10}$, absolute tolerance $2\times10^{-14}$,
maximum step $0.12$ km and upper integration radius 35 km.
Add a constant to $\nu$ so that $e^{\nu(R)}=H(R)$.

For the pulsations use the variable-$c_r^2$ system of the main text
with $K$ supplemented by $-q^2w/(r^3H)$ in the charged case,
$\Pi=0$, $c_r^2=1/3$ and $a_\Pi=b_\Pi=0$.
With $\eta/w_c$ as the second variable, start at $r_0=10^{-5}R$
with $(\zeta,\eta/w_c)=(1,-3c_{r,c}^2)$. For the charged model we use the phase equation in dimensional
variables with $\theta(r_0)=-\pi/4$. We find the fundamental root
in $[-0.03,0.15]$ km$^{-2}$ with absolute root tolerance
$10^{-12}$ km$^{-2}$ and relative and absolute integration tolerances
$2\times10^{-9}$ and $2\times10^{-10}$, respectively. To locate the
reference masses we maximize the mass over $\rho_c\in[300,2000]$
MeV fm$^{-3}$ by bounded scalar maximization with density tolerance
$10^{-5}$ MeV fm$^{-3}$.
The zero-mode density is bracketed between $0.95$ and $1.7$ times
the maximum-mass density. For the frequency curves at
$\beta_{\rm ch}=0,0.0005$, solve the equilibrium mass for
$M/M_\odot=0.7,0.8,\ldots,1.9$ on the low-density branch
(bracket $245$ MeV fm$^{-3}$ to the maximum-mass density), and
include 13 equally spaced densities from the $1.9M_\odot$ model
to the zero-mode density as well as the maximum-mass density.
The plotted angular frequency in $10^3\,\mathrm{s}^{-1}$ is
$(c/10^6)\sqrt{\max(0,\omega^2)}$ for $\omega^2$ in km$^{-2}$;
negative eigenvalues are retained in the stability calculation.

For Horvat's singular surface integrate the normalized two-variable
system with relative tolerance $2\times10^{-10}$ and absolute
tolerance $10^{-11}$ from $r=\delta R$ to $R/2$ and from
$r=(1-\delta)R$ to $R/2$, with initial states
$(1,-3c_{r,c}^2)$ and $(1,0)$, respectively. Divide the determinant
of the two matching vectors by the product of their Euclidean norms.
Bracket its first three roots by sign changes on 105 equally spaced
points in $[-0.012,0.09]$ km$^{-2}$ and use Brent tolerance
$2\times10^{-13}$ km$^{-2}$. Use $\delta=10^{-6}$ for the reported
reference spectrum and $10^{-4},10^{-5},10^{-6}$ for refinement.
The maximum-mass density is sought in $[1.4,2.3]$ and the
zero-frequency density in $[1.5,2.2]$, in units of
$10^{15}$ g cm$^{-3}$. For the marginal plot, use 17 densities
spanning $\rho_{c,0}\pm0.12$ in these units, a cutoff $10^{-5}$,
and a fundamental bracket $[-0.003,0.003]$ km$^{-2}$.
At the matching point scale the inward solution by the scalar
projection of the outward vector onto it. Plot
$u=r^3e^{-\nu/2}\zeta$ at 1001 equally spaced radii between the
two cutoffs, normalized by its value at the outer cutoff.

\begin{table}[tbp]
\centering
\caption{Calculated maximum-mass charged reference configurations.
The density is in MeV fm$^{-3}$, mass in $M_\odot$ and radius in km.
The charge coefficient is in $M_\odot\,\mathrm{km}^{-3}$.}
\label{tab:app-charged}
\begin{tabular}{rrrr}
\toprule
$10^4\beta_{\rm ch}$ & $\rho_c$ & $M$ & $R$\\
\midrule
5 & 993.5493 & 2.071595 & 11.0463\\
6 & 920.9811 & 2.127959 & 11.2169\\
7 & 833.8081 & 2.203996 & 11.4417\\
8 & 730.9467 & 2.308616 & 11.7412\\
9 & 610.4576 & 2.459489 & 12.1538\\
10 & 467.9422 & 2.699594 & 12.7666\\
\bottomrule
\end{tabular}
\end{table}

\begin{table*}[tbp]
\centering
\caption{Observational inputs used solely for the dimensional
mass--radius comparison. The asymmetric uncertainties are the marginal
intervals adopted from the cited studies. A dash denotes that no radius
was used. No observational fit or likelihood calculation is performed.}
\label{tab:app-observations}
\begin{tabular}{lccc}
\toprule
Source & $M/M_\odot$ & $R$ (km) & Reference\\
\midrule
PSR J0030+0451 (PDT-U) & $1.43^{+0.20}_{-0.17}$ & $12.68^{+1.31}_{-1.04}$ & \cite{kini2026}\\
PSR J0740+6620 & $2.073\pm0.069$ & $12.49^{+1.28}_{-0.88}$ & \cite{salmi2024}\\
XTE J1814--338 (constrained background) & $1.21\pm0.05$ & $7.0\pm0.4$ & \cite{kini2024xte}\\
SMC X-1 & $1.04\pm0.09$ & -- & \cite{rawls2011}\\
LMC X-4 & $1.29\pm0.05$ & -- & \cite{rawls2011}\\
\bottomrule
\end{tabular}
\end{table*}
For the exact-star physical frequencies, use the bag scale and
conversion in Eq.~\eqref{eq:rp_frequency_conversion}, with
$R=a\sqrt y$ and $M/R$ from Eq.~\eqref{eq:rp_compactness}.
For the mass--radius plot we take the values of
Table~\ref{tab:app-observations}. Where only a mass is available we
show its interval as a horizontal band; otherwise we show separate
mass and radius error bars. For the electric field and
Schwinger comparison use the SI conversion of the main text,
$e=1.602176634\times10^{-19}$ C,
$\hbar=1.054571817\times10^{-34}$ J s,
$m_e=9.1093837\times10^{-31}$ kg and
$\epsilon_0=8.8541878\times10^{-12}$ F m$^{-1}$.
The observational table is a transcription of the adopted summaries,
not an independent reconstruction of the observational analyses.

\FloatBarrier

\end{document}